\documentclass[12pt]{article}
\usepackage{amsmath}      
\allowdisplaybreaks[4]
\usepackage{graphicx} 
\usepackage{amsthm}
\usepackage{mathrsfs}
\usepackage{datetime2}
\usepackage{url}
\usepackage{bbm}
\usepackage[margin=20mm]{geometry}
\usepackage{graphicx}
\usepackage[
    colorlinks=true,
    citecolor=red,
    linkcolor=black,
    urlcolor=blue
]{hyperref}
\title{Non-relativistic limit of ultraviolet renormalized semi-relativistic Nelson model}
\author{
Soichiro Sakamoto \thanks{Joint Graduate School of Mathematics for Innovation, Kyushu University}\\
}

\date{December 2026}

\theoremstyle{definition}
\newtheorem{definition}{Definition}[section]
\newtheorem{proposition}[definition]{Proposition}
\newtheorem{lemma}[definition]{Lemma}
\newtheorem{theorem}[definition]{Theorem}
\newtheorem{corollary}[definition]{Corollary}
\newtheorem{assumption}[definition]{Assumption}
\newtheorem{remark}[definition]{Remark}

\theoremstyle{plain}
\numberwithin{equation}{section}
\theoremstyle{remark}
\usepackage{amsmath, amssymb}
\begin{document}
\newcommand{\norm}[1]{\left\lVert #1 \right\rVert}

\maketitle
\begin{abstract}
The non-relativistic limit of the ultraviolet-renormalized semi-relativistic Nelson model in two dimensions is investigated. Although an operator-theoretic representation of the renormalized Hamiltonian is available, its kinetic-energy term has a complicated form, making a direct operator-theoretic analysis of the non-relativistic limit difficult. The Feynman-Kac formula for the heat semigroup of this Hamiltonian has already been established and is expressed mainly in terms of a Lévy process. Using this representation, we prove that the heat semigroup of the renormalized semi-relativistic Nelson Hamiltonian converges to that of the non-relativistic Nelson Hamiltonian without a UV cutoff strongly as $c\to\infty$.
\end{abstract}

\tableofcontents

\newpage

\section{Introduction}
\subsection{Nelson model}
In this paper, we study the Nelson model, describing the linear interaction between spinless quantum particles and a scalar quantum field. This model was first introduced in \cite{Nel1964a}.  Depending on the choice of the kinetic energy of the particles, one distinguishes between the non-relativistic and semi-relativistic Nelson models. In the Fock space representation, the non-relativistic Nelson Hamiltonian is given by
\begin{equation}\label{eq:N.N}
H_{N}=H_p\otimes\mathbbm{1}+\mathbbm{1}\otimes{H_f}+H_I,
\end{equation}

while the semi-relativistic one is 

\begin{equation}\label{eq:R.N}
H_{N}^{c}=H_p^c\otimes\mathbbm{1}+\mathbbm{1}\otimes{H_f}+H_I.
\end{equation}

Both act on 
\[
\mathcal{F}_{N}=L^2(\mathbb{R}^{d})\otimes\mathcal{F}_b.
\]

Here $L^2(\mathbb{R}^{d})$ describes the $d$-dimensional particle space and $\mathcal{F}_b$ is the boson Fock space over $L^2(\mathbb{R}^{d})$:
\[
\mathcal{F}_b=\mathbb{C}\oplus{\bigoplus_{n=1}^{\infty}L^2_{sym}(\mathbb{R}^{dn})},
\]

where $L^2_{sym}(\mathbb{R}^{dn})$ is the set of all functions
$\phi\in L^2(\mathbb{R}^{dn})$ satisfying
\[
\phi(k_1,\ldots,k_n)
=
\phi(k_{\pi(1)},\ldots,k_{\pi(n)})\quad \text{a.e.} 
\quad k=(k_1,\ldots,k_n)\in{\mathbb{R}^{dn}} 
\]
for every permutation $\pi$ of $\{1,\ldots,n\}$.
We denote the Fock vacuum by
\[
\mathbbm{1}_{\mathcal F_b}
=
1\oplus0\oplus0\oplus\cdots
\in\mathcal F_b,
\]
and in what follows write $\mathbbm{1}$ for simplicity when no confusion arises.

\quad We explain the particle Hamiltonian. The non-relativistic Schr\"odinger operator is given by
\[
H_p=-\frac{1}{2m}\Delta+V,
\]
where $m>0$ is the particle mass and $V:\mathbb{R}^{d}\to\mathbb{R}$ is an external potential, which is a multiplication operator on $L^2(\mathbb{R}^{d})$.
On the other hand, the semi-relativistic Schr\"odinger operator is given by
\[
H_p^c = \sqrt{ -c^2 {\Delta} + m^2 c^4 } - mc^2 + V,
\]
where $c>0$ is the speed of light.

\quad Let $f\in{L^2(\mathbb{R}^{d})}$. We denote the creation and annihilation operators by $a^{*}(f)$ and $a(f)$, respectively.
They satisfy the canonical commutation relations:
\[
[a(f),a^{*}(g)]=(\Bar{f},g), \quad [a(f),a(g)]=[a^{*}(f),a^{*}(g)]=0,\quad {f,g\in{L^2(\mathbb{R}^{d})}},
\]
We denote the dispersion relation by $\omega(k)$, and we choose it to be $\omega(k)=\sqrt{|k|^2+m_b^2}$, where $m_b\ge0$ is the mass of a single boson. Then $H_f$ is given by the second quantization of the multiplication operator $\omega$, i.e.,
\[
H_{\mathrm f}\prod_{j=1}^{n} a^{*}(f_j)\mathbbm{1}
=
\sum_{j=1}^{n}
a^{*}(f_1)\cdots a^{*}(\omega f_j)\cdots a^{*}(f_n)\mathbbm{1},
\qquad
H_{\mathrm f}\mathbbm{1}
=
\mathbbm{1},
\]
where $f_1,...,f_n \in D(\omega)$.

\quad $H_I$ represents the interaction Hamiltonian between the particles and the quantum field. We introduce $\mathcal{F}_{N}$ as the space of $\mathcal{F}_{b}$-valued $L^2$-functions on $\mathbb{R}^d$, i.e.,
\[
\mathcal{F}_{N}= \int_{\mathbb{R}^d}^{\oplus}\mathcal{F}_{b}dx=\Biggl\{F:\mathbb{R}^d\to{\mathcal{F}_{b}}\bigg|\int_{\mathbb{R}^d}{\|F(x)\|^2_{\mathcal{F}_{b}}}dx<{\infty}\Biggr\}.
\]

We denote a UV cutoff function by $\varphi$, and assume that $\varphi$ satisfies
\begin{equation}\label{eq:charge}
\varphi\in\mathscr{S}'(\mathbb{R}^d),\;
\overline{\widehat{\varphi}(k)}=\widehat{\varphi}(-k) \;\text{and}\;
\frac{\widehat{\varphi}}{\sqrt{\omega}},\,
\frac{\widehat{\varphi}}{\omega}\in L^2(\mathbb{R}^d).    
\end{equation}

For each $x\in{\mathbb{R}^d}$, we define the operator $H_I(x)$ on $\mathcal{F}_{b}$ as follows:
\begin{align*}
H_I(x)
= \frac{1}{\sqrt{2}}\int_{\mathbb{R}^d}
\frac{\widehat{\varphi}(k)}{\sqrt{\omega(k)}}
\left(
e^{-ik\cdot x}a^*(k)
+
e^{ik\cdot x}a(k)
\right)dk.
\end{align*}
where $\widetilde{\widehat{\varphi}}(k)={\widehat{\varphi}}(-k)$. Note that $H_I(x)$ is symmetric. By Nelson's analytic vector theorem, $H_I(x)$ is essentially self-adjoint on the following dense subspace of $\mathcal{F}_b$:
\[
\mathcal{F}_{b,\mathrm{fin}}
=
\left\{
\Psi=(\Psi^{(n)})_{n\ge0}\in\mathcal{F}_b
\;\middle|\;
\Psi^{(m)}=0
\ \text{for all }m\ge M
\ \text{for some }M\in\mathbb{N}
\right\}.
\]

We denote the self-adjoint extension of $H_I(x)$ by $\overline{H_I(x)}$. Then $H_I$ is given by 
\begin{align*}
H_I=\int_{\mathbb{R}^d}^{\oplus}\overline{H_I(x)}\,dx,
\end{align*}
with the domain
\begin{align*}
D(H_I)=\Biggl\{\Psi\in\mathcal{F}_N\;\Bigg|\;
\Psi(x)\in D\bigl(\overline{H_I(x)}\bigr)\ \text{for a.e. }x\in\mathbb{R}^d
\ \text{and}\ 
\int_{\mathbb{R}^d}\bigl\|\overline{H_I(x)}\Psi(x)\bigr\|_{\mathcal{F}_b}^{2}\,dx<\infty\Biggr\}.
\end{align*}
We make the following assumption.
\begin{assumption}\label{ass:1}
\leavevmode\hfill\\[-0.8\baselineskip]
\begin{enumerate}
\item[(i)] $V \in C_b(\mathbb{R}^d)$.
\item[(ii)] $m_b>0$.
\end{enumerate}
\end{assumption}

We introduce the label $\#$, which stands for either the non-relativistic or the semi-relativistic case; that is, $H_{N}^{\#}$ and $H_{p}^{\#}$ denote $H_{N}$ and $H_{p}$, or $H_{N}^{c}$ and $H_{p}^{c}$, respectively.
Under Assumption 1.1 and \eqref{eq:charge}, it is known that $H_N^\#$ is self-adjoint on 
\begin{align*}
D(H_N^{\#}) &= D(H_p^{\#} \otimes \mathbbm{1}) \cap D(\mathbbm{1} \otimes H_f).
\end{align*}
\subsection{UV Renormalization of Nelson Hamiltonians}
\quad Let $d=3$. In \cite{GHL2014, Nel1964a}, it is investigated whether $H_N$ can be defined by taking the limit of the charge distribution $\widehat{\varphi} \to \mathbbm{1}$ from a physical point of view. However, this is a subtle problem, since the condition \eqref{eq:charge} no longer holds true. For simplicity, we choose the UV cutoff function to be
\[
\widehat{\varphi_\Lambda}(k) = \mathbbm{1}_{\{|k| \le \Lambda\}}(k),
\]
where $\Lambda \in (0, \infty)$ is the UV cutoff parameter. We denote the Nelson Hamiltonian corresponding to $\widehat{\varphi_\Lambda}$ by $H_N^{\Lambda}$.
\cite{Nel1964a} shows that there exist $E_{\Lambda}$ and a self-adjoint operator $H_{N}^{ren}$ such that
\[
H_N^{\Lambda}-2E_{\Lambda}\to H_N^{ren}
\]
as $\Lambda\to{\infty}$ in the strong resolvent sense. Here $E_{\Lambda}$ is given by
\begin{equation}\label{eq:Energy}
E_{\Lambda}=-\int_{\mathbb{R}^3}\frac{|\widehat{\varphi_\Lambda}(k)|^2}{2\omega(k)}\beta(k)dk,
\end{equation}
where 
\begin{equation}\label{eq:beta}
\beta(k)=\frac{1}{\omega(k)+\frac{|k|^2}{2m}}.
\end{equation}

We ensure that $\widehat{\varphi}_{\infty}(k) = \mathbbm{1}$ and notice that $E_{\Lambda}\to-{\infty}$ as $\Lambda \to\infty$.  
In \cite{GHL2014}, the UV renormalization is also shown
\begin{equation}\label{eq:ren}
\operatorname*{s-lim}_{{\Lambda}\to{\infty}}e^{-t(H_{N}^{\Lambda}-2E_{\Lambda})}=e^{-tH_{N}^{ren}},\;\;\;\text{for}\;\;\text{all}\;\;t\ge0   
\end{equation}
by the probabilistic method. In \cite{GHL2014}, \eqref{eq:ren} is proved by using the Feynman--Kac formula (FKF), which provides a probabilistic representation for the semigroup generated by the Nelson Hamiltonian. The characteristic feature of this method is that the renormalization energy $E_{\Lambda}$ arises naturally from applying the Itô formula to the pair potential appearing in the Feynman–Kac formula for the vacuum expectation of $e^{-t(H_N^{\Lambda}-E_{\Lambda})}$. In addition, \cite{MM2018} derives the FKF for $e^{-tH_N^{ren}}$, which contributed to proving the existence, the absence, and the uniqueness of a ground state for $H_{N}^{ren}$ under appropriate conditions in \cite{HM2021}. Its exponential localization is also argued by the Gibbs measure associated with the ground state of $H_N^{ren}$ in \cite{HM2021}. Also, the FKF allows us to analyze the spatial decay of the ground state of Hamiltonians, and that of $H_N^{ren}$ is investigated in \cite{HM2026}. In addition, the renormalized non-relativistic Nelson Hamiltonian at the fixed total momentum is defined in \cite{Can1971}, and properties of its semigroup and resolvent are investigated in \cite{HH2024,Lam2021, Miy2019}. In \cite{LS2019}, $H_N^{ren}$ is constructed by means of
interior-boundary conditions, which leads to an explicit
operator-theoretic description of $H_N^{ren}$.

\quad Let $d=2$. Under Assumption 1.1 and $\widehat{\varphi_\Lambda}(k)=\mathbbm{1}_{\{{|k|\le\Lambda}\}}$, we also denote the corresponding semi-relativistic Nelson Hamiltonian by $H_{N}^{c,\Lambda}$. In \cite{HM2024}, it is shown that there exists a self-adjoint operator such that
\begin{equation}\label{eq:RelRen}
\operatorname*{s-lim}_{{\Lambda}\to{\infty}}e^{-t(H_{N}^{c,\Lambda}-2E_{\Lambda}^{c})}=e^{-tH_{N}^{c,ren}}, 
\end{equation}
where
\begin{equation}\label{eq:Rel-Energy}
E_{\Lambda}^{c}=-\int_{\mathbb{R}^2}\frac{|\widehat{\varphi_\Lambda}(k)|^2}{2\omega(k)}\beta_{c}(k)dk,
\end{equation}
and 
\[
\beta_{c}(k)=\frac{1}{\omega(k)+\sqrt{c^2 {|k|^2} + m^2 c^4 } - mc^2}.
\]
The FKF of $e^{-tH_N^{c,ren}}$ is also established in \cite{HM2024}, and this is used for analysing the asymptotic behavior of the minimal energy of $H_{N}^{c,ren}$ as $m_{b}\to{0}$. Furthermore, \cite{HM2023} investigates the renormalizability of the translation-invariant semi-relativistic model, and provide the corresponding FKF for its Hamiltonian.  In \cite{Gross1973, Sch2019,Slo1974}, the renormalizability of this Hamiltonian is shown by the operator-theoretic method in the case of $V=0$. In particular, an explicit description of $H_N^{c,ren}$ is given
in~\cite{Sch2019}.

\subsection{Non-relativistic limit problem}

Since
\begin{align}\label{eq: conv rel-function}
\lim_{c\to\infty}
\Bigl(\sqrt{c^2|k|^2+m^2c^4}-mc^2\Bigr)
=\frac{|k|^2}{2m},
\qquad k\in\mathbb{R}^2,
\end{align}
one expects that the renormalized semi-relativistic Nelson Hamiltonian
$H_N^{c,\mathrm{ren}}$ converges to the
ultraviolet-cutoff-free non-relativistic Nelson Hamiltonian
$H_N^{\mathrm{ren}}$ as $c\to\infty$.

Non-relativistic limits have been extensively studied for various
relativistic quantum systems, including the Dirac operator
\cite{BMP1998,Hun1975,Tha1992}, the Klein--Gordon equations
\cite{CC1981,Schoene1979,Ves1983}, and models of relativistic
quantum electrodynamics
\cite{Arai1990,Ara2003,Hir2019,Sto2009}.
These studies employ various operator-theoretic methods to establish
convergences to the corresponding non-relativistic quantum models.

An alternative approach is based on FKFs.
For semi-relativistic Schrödinger operators, non-relativistic limits
have been studied in \cite{Ichi1987} and \cite{Sak2026}, using the
FKFs developed in \cite{IT1986} and \cite{HIL2009}, respectively.
Although an operator-theoretic representation of the renormalized Nelson Hamiltonian is available from \cite{Sch2019}, its kinetic-energy term takes a rather complicated form. Furthermore, \cite{Sch2019} also showed that the form domain of the renormalized Hamiltonian has a trivial intersection with that of the corresponding free Hamiltonian, namely,
\[
D(H_N^{c,ren})\cap (D(H_p^{c} \otimes \mathbbm{1}) \cap D(\mathbbm{1} \otimes H_f))=\{0\}.
\]
These features make a direct operator-theoretic analysis of the non-relativistic limit difficult.
In this paper, we therefore adopt an FKF approach to establish the strong convergence of the heat semigroups associated with $H_N^{c,\mathrm{ren}}$ and $H_N^{\mathrm{ren}}$ as $c\to\infty$, by exploiting the convergence of the underlying stochastic processes and stochastic integrals.
\\

 We introduce an alternative assumption:
\begin{assumption}\label{ass:2}
\leavevmode\hfill\\[-0.8\baselineskip]
\begin{enumerate}
\item[(i)] $V \in C_b^1(\mathbb{R}^d)$.
\item[(ii)] $m_b > 0$.
\end{enumerate}
\end{assumption}
In this paper, we obtain the following two results:
\begin{enumerate}
\item
Let $d=2$, and let $H_{N}^{\Lambda}$ denote the non-relativistic Nelson Hamiltonian with $\widehat{\varphi_\Lambda}(k)=\mathbbm{1}_{\{|k|\le\Lambda\}}$. Then, under Assumption 1.1, there exists a self-adjoint operator $H_N^{ren}$ such that
\[
\operatorname*{s-lim}_{\Lambda\to\infty} e^{-t(H_{N}^{\Lambda}-2E_{\Lambda})} = e^{-t H_{N}^{ren}}, \quad t \ge 0,
\]
where $E_{\Lambda}$ is obtained from \eqref{eq:Energy} by replacing the domain of integration $\mathbb{R}^3$ with $\mathbb{R}^2$. In addition, we derive the FKF for $e^{-t H_{N}^{ren}}$.
\item
We suppose  Assumption 1.2. Then we have
\[
\operatorname*{s-lim}_{c\to{\infty}}e^{-tH_{N}^{c,ren}}=e^{-tH_{N}^{ren}},\quad t\ge0.
\]
\end{enumerate}
\begin{remark}
Since $E_{\infty}<\infty$ for $d=2$, it is not necessary to subtract $E_{\Lambda}$ when removing the cutoff from $H_N^{\Lambda}$. However, for the subsequent discussion of the non-relativistic limit, we consider the Hamiltonian obtained by subtracting $E_{\infty}$.
\end{remark}
\section{Non-relativistic Nelson Hamiltonian without UV cutoff}
\subsection{Feynman-Kac formula for Nelson model with UV cutoff}
Throughout this section we suppose Assumption 1.1. To construct the Nelson Hamiltonian without UV cutoff, we first derive the FKF for the Nelson Hamiltonian with the UV cutoff.
Let $f \in L^2(\mathbb{R}^2)$. We define the operators $e^{a^\#(f)}$ by
\begin{gather*}
e^{a^\#(f)} = \sum_{n=0}^{\infty} \frac{a^\#(f)^n}{n!}, \\
D(e^{a^\#(f)}) = \Biggl\{ \Psi \in \bigcap_{n=1}^{\infty} D(a^\#(f)^n) \;\Bigg|\; \sum_{n=0}^{\infty} \frac{\|a^\#(f)^n \Psi\|_{\mathcal{F}_{b}}}{n!} < \infty \Biggr\},
\end{gather*}
where the symbol $\#$ stands for either the annihilation or creation operators. Note that $e^{a^\#(f)}$ is closed on $D(e^{a^\#(f)})$. 
In addition, we set
\begin{equation}\label{eq:F}
F_{t}(f)=e^{a^{*}(f)}e^{-t{H_f}},\;\;t\ge0.  
\end{equation}
Then the lemma below follows.
\begin{lemma}\label{eval:ex b'dd}
Let $t>0$ and $f,g\in D(1/\sqrt{\omega})$. Then $F_{\frac{t}{2}}(f)$ and ${F_{\frac{t}{2}}(f)}^{*}$ are bounded. Also, we have
\begin{equation}\label{eq:b'dd of F}
\left\| F_{\frac{t}{2}}(f) \right\| 
\le 
\sqrt{2} e^{2({\frac{2}{t}{\vee}1})\|f\|_{\omega}^2},
\end{equation}
where $\|{\cdot}\|_{\omega}^{2}={\|{\cdot}\|^2}+{{\|{\cdot}/\sqrt{{\omega}}\|^2}}$. In particular, $F_{\frac{t}{2}}(f){F_{\frac{t}{2}}(f)}^{*}$ is bounded and its bound is given by 
\begin{gather}\label{eq:b'dd of FF*}
\|F_{\frac{t}{2}}(f) F_{\frac{t}{2}}(f)^*\| 
\le 
2 e^{4\left({\frac{2}{t}{\vee}1}\right)\|f\|_{\omega}^2}.    
\end{gather}
Furthermore, we have
\begin{gather}\label{eq:diference of FF*}
\left\|F_{\frac{t}{2}}(f)^\#-F_{\frac{t}{2}}(g)^\#\right\|
\le
\sqrt{2}\|f-g\|_{\omega}
e^{2\left(\frac{2}{t}\vee1\right)
\left(\|f\|_{\omega}^2+\|g\|_{\omega}^2+1\right)},
\end{gather}
where $F_{\frac{t}{2}}(f)^\#$ stands for $F_{\frac{t}{2}}(f)$ or $F_{\frac{t}{2}}(f)^*$ .
In particular, for $f,g,\widetilde{f},\widetilde{g}\in D(1/\sqrt{\omega})$, we have
\begin{equation}\label{eq:diference of FF*2}
\begin{aligned}
&\Bigl\| F_{\frac{t}{2}}(f)\,F_{\frac{t}{2}}(g)^{*}
        - F_{\frac{t}{2}}(\widetilde{f})\,F_{\frac{t}{2}}(\widetilde{g})^{*} \Bigr\| \\[4pt]
&\quad \le 2\,\|f-\widetilde{f}\|_{\omega}\,
   e^{2\left(\frac{2}{t}\vee 1\right)\left(\|f\|_{\omega}^{2}+\|\widetilde{f}\|_{\omega}^{2}+1\right)}\,
   e^{2\left(\frac{2}{t}\vee 1\right)\left(\|g\|_{\omega}^{2}\vee\|\widetilde{g}\|_{\omega}^{2}\right)} \\[4pt]
&\qquad + 2\,\|g-\widetilde{g}\|_{\omega}\,
   e^{2\left(\frac{2}{t}\vee 1\right)\left(\|g\|_{\omega}^{2}+\|\widetilde{g}\|_{\omega}^{2}+1\right)}\,
   e^{2\left(\frac{2}{t}\vee 1\right)\left(\|f\|_{\omega}^{2}\vee\|\widetilde{f}\|_{\omega}^{2}\right)}.
\end{aligned}
\end{equation}
\begin{proof}
See \cite[Corollary 1.34]{LH2020} and \cite[Corollary 1.35]{LH2020}.
\end{proof}
\end{lemma}
Let $\Lambda\in(0,\infty)$. We write
\begin{equation}\label{eq:W}
W_{\Lambda}(x,t)=\int_{\mathbb{R}^2}\frac{|\widehat{\varphi_\Lambda}(k)|^2}{2\omega(k)}e^{-ik{\cdot}x}e^{-\omega(k)|t|}dk,\;\;(x,t)\in{\mathbb{R}^2\times\mathbb{R}}. 
\end{equation}
Let $(B_t)_{t\ge0}$ be the two-dimensional Brownian motion on the Wiener space $(\mathscr{X},\mathcal{B}(\mathscr{X}),\mathcal{W})$, where $\mathscr{X}=C([0,\infty);\mathbb{R}^2)$ and $\mathcal{W}$ is the Wiener measure. Then we denote the pair potential by
\begin{equation}\label{eq:Pair}
S_t^{\Lambda}=\int_{0}^{t}\int_{0}^{t}W_{\Lambda}(B_{\frac{s}{m}}-B_{\frac{r}{m}},s-r)dsdr.       
\end{equation}
We introduce notations in probability theory. Let $(X_t)_{t\ge0}$ be a random process on a probability space $(\Omega,\mathcal{F},P)$. From now on, we write 
\[
\mathbb{E}_P^{x}[f(X_t)]=\int_{\Omega}f(X_t(\omega)+x)dP(\omega).
\]
First, only in the case where thea UV cutoffis imposed, we can derive the FKF of $e^{-tH_{N}^{\Lambda}}$.
\begin{proposition}
Let $t\ge0$, and $\Lambda\in(0,\infty)$.  For $\Phi,\Psi\in{\mathcal{F}_N}$, we have
\begin{equation}\label{eq:FKF finite}
(\Phi,e^{-tH_{N}^{\Lambda}}\Psi)=\int_{\mathbb{R}^2}\mathbb{E}_{\mathcal{W}}^{x}\left[e^{-\int_0^{t}
V(B_{\frac{s}{m}}){ds}}e^{S_t^{\Lambda}}\left({\Phi(B_0)},F_{\frac{t}{2}}(U_t^{+,\Lambda})F_{\frac{t}{2}}(U_t^{-,\Lambda})^{*}\Psi(B_{\frac{t}{m}})\right)_{\mathcal{F}_b}\right]dx,
\end{equation}
where 
\begin{equation}
U_t^{+,\Lambda}(k)=-\frac{1}{\sqrt{2}}\int_{0}^{t}\frac{\widehat{\varphi_\Lambda}(k)}{\sqrt{\omega(k)}}e^{-ik{\cdot}B_{\frac{s}{m}}}e^{-s\omega(k)}ds,\;\;
U_t^{-,\Lambda}(k)=-\frac{1}{\sqrt{2}}\int_{0}^{t}\frac{\widehat{\varphi_\Lambda}(k)}{\sqrt{\omega(k)}}e^{-ik{\cdot}B_{\frac{s}{m}}}e^{-(t-s)\omega(k)}ds.
\end{equation}
\begin{proof}
We can transform FKF in \cite[Theorem 2.12]{LH2020} into \eqref{eq:FKF finite} by the Baker-Campbell-Hausdorff formula and intertwining properties. The details of this calculation is treated in \cite[Theorem 2.120]{LH2020}. 
\end{proof}
\end{proposition}
\begin{remark}\label{rem: Est U}
By the same calculation as \cite[Lemma B.1]{HM2024}, for all $\Lambda\in(0,\infty]$, we have
\begin{equation}\label{eq: b'dd U}
\sup_{\Lambda\in{(0,\infty]}}{\|U_t^{\pm,\Lambda}\|_{L^2}^{2}}\le\frac{2\pi}{m_b},\;\;
\sup_{\Lambda\in{(0,\infty]}}{\|\frac{U_t^{\pm,\Lambda}}{\sqrt{\omega}}\|_{L^2}^{2}}\le\frac{2\pi{t}}{m_b}.
\end{equation}
uniformly with respect to paths on $\mathscr{X}$. Therefore, operators $F_{\frac{t}{2}}(U_t^{+,\Lambda})$ and $F_{\frac{t}{2}}(U_t^{-,\Lambda})$ are well-defined for every path on $\mathscr{X}$. In particular, we can also see that 
\begin{equation}\label{eq b'dd FF*}
\sup_{\Lambda\in{(0,\infty]}}\left\| F_{\frac{t}{2}}(U_t^{+,\Lambda}) F_{\frac{t}{2}}(U_t^{-,\Lambda})^* \right\| 
\le
2 \exp \biggl(\frac{16\pi^2}{m_b^2}\left(\frac{2}{t}{\vee}1\right)(1+t^2) \biggr)
\end{equation}
uniformly with respect to paths on $\mathscr{X}$. By using \eqref{eq:diference of FF*2}, for all $p>0$, we have 
\begin{align}\label{eq: conv F}
\sup_{x \in \mathbb{R}^2} \mathbb{E}_{\mathcal{W}}^x \left[ \left\| F_{\frac{t}{2}}(U_t^{+,\Lambda})F_{\frac{t}{2}}(U_t^{-,\Lambda})^* -F_{\frac{t}{2}}(U_t^{+,\infty})F_{\frac{t}{2}}(U_t^{-,\infty})^* \right\|^p \right] \to 0 \qquad (\Lambda \to \infty).
\end{align}
\end{remark}
\subsection{Removal of UV cutoff}
We construct the two dimensional non-relativistic Nelson Hamiltonian without UV cutoff. Similarly to \cite{GHL2014,HM2024}, $E_{\Lambda}$ is derived by decomposing the pair potential into a stochastic integral and a Lebesgue integral. 
For ${\Lambda}\in{(0,\infty]}$, we define the function
\begin{equation}\label{eq:u}
u_{\Lambda}(x,t)=\int_{\mathbb{R}^2}{\frac{|\widehat{\varphi_\Lambda}(k)|^2{e^{-ik{\cdot}x-|t|\omega(k)}}}{2\omega(k)}}\beta(k)dk \qquad {(x,t)\in{\mathbb{R}}^2\times{[0,\infty]}},   
\end{equation}
where $\beta(k)$ is given in \eqref{eq:beta}. We notice that $u_{\Lambda}(0,0)=-E_{\Lambda}$.
We consider the function
\begin{equation}\label{eq:integrand of B.M int}
h_{\Lambda}(r) = \int_{0}^r 2\nabla_x{\cdot} u_{\Lambda} \!\left( B_{\frac{r}{m}} - B_{\frac{s}{m}}, \, r-s \right) ds,
\end{equation}
where $\nabla_{x}{\cdot}u=(\frac{\partial}{\partial{x_{1}}}u,\frac{\partial}{\partial{x_{2}}}u)$. Then we consider the stochastic integral:
\begin{equation}\label{eq:B.M. integral}
M_t^{\Lambda}=\int_{0}^{t}h_{\Lambda}(r){\cdot}dB_{\frac{r}{m}}.
\end{equation}
We also define the Lebesgue integral 
\begin{equation}\label{eq:Lebesgue integral}
L_t^{\Lambda}=\int_{0}^{t}2u_{\Lambda}(B_{\frac{t}{m}}-B_{\frac{s}{m}},t-s)ds.
\end{equation}
We can transform $S_t^{\Lambda}$ into 
\begin{equation}\label{eq: S_t^{Lambda}}
S_t^{\Lambda}=2\int_{0}^{t}\int_{s}^{t}W_{\Lambda}(B_{\frac{r}{m}}-B_{\frac{s}{m}},r-s)dsdr.
\end{equation}
Then we can decompose $S_t^{\Lambda}$ as in the following lemma.
\begin{lemma}\label{lem:decomposition}
Let $t\ge0$ and $\Lambda\in{(0,\infty)}$. Then we have
\begin{equation}\label{eq:decomposition}
S_t^{\Lambda}=M_t^{\Lambda}-L_t^{\Lambda}+2tE_{\Lambda}.    
\end{equation}
\begin{proof}
The basic idea is the same as the proof of \cite[Lemma 2.7]{GHL2014}. We consider the function 
\[
\rho(x,t)=\rho(x,t,k)=e^{-ik{\cdot}x}e^{-t\omega(k)}.
\]
By using the It\^o formula, we have
\begin{align*}
\rho(B_{\frac{t}{m}},t)-\rho(B_{\frac{s}{m}},s)&=\int_{s}^{t}\nabla_{x}\rho(B_{\frac{r}{m}},r){\cdot}dB_{\frac{r}{m}}
+\int_{s}^{t}\left(\partial_t+\frac{1}{2m}\Delta_{x}\right)\rho(B_{\frac{r}{m}},r)dr\\
&=\int_{s}^{t}{-ik}\rho(B_{\frac{r}{m}},r){\cdot}dB_{\frac{r}{m}}
+\int_{s}^{t}\Bigl({-\omega(k)-\frac{|k|^2}{2m}}\Bigr)\rho(B_{\frac{r}{m}},r)dr.
\end{align*}
Multiplying by $e^{ik{\cdot}B_{\frac{s}{m}}}e^{s\omega(k)}$ on both sides above, we can obtain
\begin{align*}
&\rho(B_{\frac{t}{m}}-B_{\frac{s}{m}},t-s)-\rho(0,0)\\
&=\int_{s}^{t}{-ik}\rho(B_{\frac{r}{m}}-B_{\frac{s}{m}},r-s){\cdot}dB_{\frac{r}{m}}
+\int_{s}^{t}\Bigl({-\omega(k)-\frac{|k|^2}{2m}}\Bigr)\rho(B_{\frac{r}{m}}-B_{\frac{s}{m}},r-s)dr.
\end{align*}
Multiplying by $\frac{|\widehat{\varphi_\Lambda}(k)|^2}{2\omega(k)}\beta(k)$ on both sides and integrating with respect to $k$, we have
\begin{align*}
&\int_{\mathbb{R}^2}\frac{|\widehat{\varphi_\Lambda}(k)|^2}{2\omega(k)}\beta(k)\bigl(\rho(B_{\frac{t}{m}}-B_{\frac{s}{m}},t-s)-\rho(0,0)\bigr)dk\\
&=\int_{s}^{t}\nabla_x u_{\Lambda} \!\left( B_{\frac{r}{m}} - B_{\frac{s}{m}}, \, r-s \right){\cdot}dB_{\frac{r}{m}}
+\int_{s}^{t}\left(\partial_t+\frac{1}{2m}\Delta_{x}\right)u_{\Lambda}(B_{\frac{r}{m}}-B_{\frac{s}{m}},r-s)dr.
\end{align*}
Thus we can obtain
\begin{align*}
&u_{\Lambda}(B_{\frac{t}{m}}-B_{\frac{s}{m}},{t-s})-u_{\Lambda}(0,0)\\
&=\int_{s}^{t}\nabla_x u_{\Lambda} \!\left( B_{\frac{r}{m}} - B_{\frac{s}{m}}, \, r-s \right){\cdot}dB_{\frac{r}{m}}
+\int_{s}^{t}\left(\partial_t+\frac{1}{2m}\Delta_{x}\right)u_{\Lambda}(B_{\frac{r}{m}}-B_{\frac{s}{m}},r-s)dr.
\end{align*}
Since we have the identity
\[
\left(\partial_t+\frac{1}{2m}\Delta_{x}\right)u_{\Lambda}(x,t)=-W_{\Lambda}(x,t),
\]
we can see that
\begin{align*}
&\int_{s}^{t}W_{\Lambda}(B_{\frac{r}{m}}-B_{\frac{s}{m}},r-s)dr\\
&=u_{\Lambda}(0,0)-u_{\Lambda}(B_{\frac{t}{m}}-B_{\frac{s}{m}},{t}-s)+\int_{s}^{t}\nabla_x {\cdot} u_{\Lambda} \!\left( B_{\frac{r}{m}} - B_{\frac{s}{m}}, \, r-s \right){\cdot}dB_{\frac{r}{m}}.   
\end{align*}
Integrating $s$ from $0$ to $t$ and multiplying by $2$, we can obtain
\[
S_{t}^{\Lambda}=-2tE_{\Lambda}-\int_{0}^{t}2u_{\Lambda}(B_{\frac{t}{m}}-B_{\frac{s}{m}},t-s)ds+\int_{0}^{t}\int_{s}^{t}2\nabla_x{\cdot} u_{\Lambda} \!\left( B_{\frac{r}{m}} - B_{\frac{s}{m}}, \, r-s \right){\cdot}dB_{\frac{r}{m}}ds. 
\]
By Lemma~\ref{lem:Est M} below, we can apply the stochastic Fubini theorem (See \cite[Theorem 65]{Pro2005}) to the stochastic integral above. Hence we can obtain
\[
\int_{0}^{t}\int_{s}^{t}2\nabla_x {\cdot} u_{\Lambda} \!\left( B_{\frac{r}{m}} - B_{\frac{s}{m}}, \, r-s \right){\cdot}dB_{\frac{r}{m}}ds
=\int_{0}^{t}\int_{0}^{r}2\nabla_x {\cdot} u_{\Lambda} \!\left( B_{\frac{r}{m}} - B_{\frac{s}{m}}, \, r-s \right)ds{\cdot}dB_{\frac{r}{m}}
=M_t^{\Lambda}.
\]
Thus the proof of the lemma is completed.
\end{proof}
\end{lemma}
We estimate $M_t^{\Lambda}$ and $L_t^{\Lambda}$, and show their convergences to $M_t^{\infty}$ and $L_t^{\infty}$ as $\Lambda{\to}{\infty}$. 
\begin{lemma}\label{lem:Est L}
Let $p>0$. Then we have 
\begin{align}
&\sup_{x\in\mathbb{R}^2, \Lambda\in(0,\infty]} \mathbb{E}_{\mathcal{W}}^x \Bigl[ e^{\pm p L_t^{\Lambda}} \Bigr] \le e^{\frac{2\pi p}{m_b}}, \label{eq:b'dd L} \\ 
&\sup_{x\in\mathbb{R}^2} \mathbb{E}_{\mathcal{W}}^x \Bigl[ \Bigl| e^{\pm L_t^{\Lambda}} - e^{\pm L_t^{\infty}} \Bigr|^p \Bigr] \to 0 \qquad (\Lambda\to\infty). \label{eq:conv L}
\end{align}
\begin{proof}
We have
\begin{align}\label{eq: uniform b'dd of L}
\sup_{\Lambda\in(0,\infty]}|L_t^{\Lambda}|\le{\int_{\mathbb{R}^2}\int_{0}^{t}\frac{1}{\omega(k)}e^{-(t-s)\omega(k)}\beta(k)\,ds\,dk}    
\le\frac{2{\pi}}{m_b}
\end{align}
uniformly with respect to paths on $\mathscr{X}$.
Thus we can evaluate as \eqref{eq:b'dd L}.
Next, we show \eqref{eq:conv L}. We have
\begin{align*}
\sup_{x\in\mathbb{R}^2} \Bigl(\mathbb{E}_{\mathcal{W}}^x \Bigl[ \Bigl| e^{\pm L_t^{\Lambda}} - e^{\pm L_t^{\infty}} \Bigr|^p \Bigr]\Bigr)^2
&\le\sup_{x\in\mathbb{R}^2} \mathbb{E}_{\mathcal{W}}^x \Bigl[ \Bigl| L_t^{\Lambda} - L_t^{\infty} \Bigr|^{2p} \Bigr]\sup_{x\in\mathbb{R}^2} \mathbb{E}_{\mathcal{W}}^x \Bigl[ e^{2p({|L_t^{\Lambda}|+ |L_t^{\infty}|})} \Bigr]\\
&\le e^{\frac{4{\pi}p}{m_b}}\Bigl(\int_{|k|\ge{\Lambda}}\frac{1}{{\omega(k)}^3}dk\Bigr)^{2p}
\to0 \qquad (\Lambda{\to}{\infty}).
\end{align*}
\end{proof}
\end{lemma}
\begin{lemma}\label{lem:Est M}
Let $p > 0$. Then we have 
\begin{align}
&\sup_{x\in\mathbb{R}^2, \Lambda\in(0,\infty]} \mathbb{E}_{\mathcal{W}}^x \Bigl[ e^{p M_t^{\Lambda}} \Bigr] \le e^{mt\left(\frac{{2\pi}^2p}{m_b}\right)^{2}}, \label{eq:b'dd M} \\
&\sup_{x\in\mathbb{R}^2} \mathbb{E}_{\mathcal{W}}^x \Bigl[ \Bigl| e^{M_t^{\Lambda}} - e^{M_t^{\infty}} \Bigr|^p \Bigr] \to 0 \qquad (\Lambda\to\infty). \label{eq:conv M}
\end{align}
\begin{proof}
By the Schwarz inequality, we can estimate as 
\begin{align}\label{eq:Est M}
\begin{aligned}
\left(\mathbb{E}_{\mathcal{W}}^x\Bigl[e^{pM_t^{\Lambda}}\Bigr]\right)^2
&\le  \mathbb{E}_{\mathcal{W}}^x\Bigl[e^{2p\int_{0}^{t}h_{\Lambda}(r){\cdot}dB_{\frac{r}{m}}-2p^2\int_{0}^{t}|h_{\Lambda}(r)|^2\frac{dr}{m}}\Bigr]
\mathbb{E}_{\mathcal{W}}^x\Bigl[e^{{2p^2}\int_{0}^{t}|h_{\Lambda}(r)|^2\frac{dr}{m}}\Bigr]\\
&= \mathbb{E}_{\mathcal{W}}^x\Bigl[e^{2p^2\int_{0}^{t}|h_{\Lambda}(r)|^2\frac{dr}{m}}\Bigr].
\end{aligned}
\end{align}
In the second equality, we used the Girsanov theorem. For each $x{\in}\mathbb{R}^2$, and each path on $\mathscr{X}$, we have
\begin{equation}\label{eq:eva h}
\begin{aligned}
\sup_{r>0,{\Lambda}\in{(0,\infty]}}|h_{\Lambda}(r)|&=\Bigl(\int_{\mathbb{R}^2}\int_{0}^{r}|k|\frac{1}{\omega(k)}e^{-(r-s)\omega(k)}\beta(k)\Bigr)
\le\int_{\mathbb{R}^2}\frac{2m}{\omega(k)^2|k|}dk\le
\frac{2{\pi}^2m}{m_b}.
\end{aligned}    
\end{equation}
Thus we can obtain \eqref{eq:b'dd M}. Next, we show \eqref{eq:conv M}. By the Schwarz inequality and \eqref{eq:b'dd M}, we have
\begin{align}
\begin{aligned}
\left(\mathbb{E}_{\mathcal{W}}^x \Bigl[ \Bigl| e^{M_t^{\Lambda}} - e^{M_t^{\infty}} \Bigr|^{p} \Bigr]\right)^2
&\le \mathbb{E}_{\mathcal{W}}^x\left[e^{2pM_t^{\infty}}\right]\sup_{x\in\mathbb{R}^2}\mathbb{E}_{\mathcal{W}}^x \Bigl[ \Bigl|e^{(M_t^{\infty}-M_t^{\Lambda})}-1 \Bigr|^{2p} \Bigr]\\
&=e^{mt\left(\frac{4{\pi}^2p}{m_b}\right)^{2}}\sup_{x\in\mathbb{R}^2}\mathbb{E}_{\mathcal{W}}^x \Bigl[ \Bigl|e^{(M_t^{\infty}-M_t^{\Lambda})}-1 
\Bigr|^{2p} \Bigr].
\end{aligned}
\end{align}
Hence it suffices to show that
\begin{align}\label{eq: conv M to 1}
\lim_{{\Lambda}\to{\infty}}\sup_{x\in{\mathbb{R}^2}}\mathbb{E}_{\mathcal{W}}^x\Bigl[e^{q(M_t^{\infty}-M_t^{\Lambda})}\Bigr]=1, 
\end{align}
for all $q>0$. We denote $h_{\Lambda}-h_{\infty}$ by ${\delta_{\Lambda}}h$ so that 
\[
M_t^{\infty}-M_t^{\Lambda}=\int_{0}^{t}{\delta_{\Lambda}}h(r){\cdot}dB_{\frac{r}{m}}.
\]
Since we have
\begin{align}\label{eq:Girsanov}
\mathbb{E}_{\mathcal{W}}^x\Bigl[e^{q\int_{0}^{t}{\delta_{\Lambda}}h(r){\cdot}dB_{\frac{r}{m}}-\frac{q^2}{2}\int_{0}^{t}|{\delta_{\Lambda}}h(r)|^2\frac{dr}{m}}\Bigr]=1  \end{align}
by the Girsanov theorem, we can obtain 
\begin{align}\label{eq:conv delta}
\begin{aligned}
&\sup_{x\in{\mathbb{R}^2}}\Bigl(\mathbb{E}_{\mathcal{W}}^x\Bigl[ \Bigl|e^{q(M_t^{\infty}-M_t^{\Lambda})}\Bigr]-1\Bigr)^2\\
&\le\sup_{{\Lambda}\in{(0,\infty],x\in{\mathbb{R}^2}}}\mathbb{E}_{\mathcal{W}}^x\Bigl[e^{2q\int_{0}^{t}{\delta_{\Lambda}}h(r){\cdot}dB_{\frac{r}{m}}}\Bigr]
\sup_{x\in{\mathbb{R}^2}}\mathbb{E}_{\mathcal{W}}^x\Bigl[\Bigl(1-e^{-\frac{q^2}{2}\int_{0}^{t}|{\delta_{\Lambda}}h(r)|^2\frac{dr}{m}}\Bigr)^2\Bigr]\\
&\le\sup_{{\Lambda}\in{(0,\infty]},x\in{\mathbb{R}^2}}\mathbb{E}_{\mathcal{W}}^0\Bigl[e^{2q\int_{0}^{t}{\delta_{\Lambda}}h(r){\cdot}dB_{\frac{r}{m}}}\Bigr]
\sup_{x\in{\mathbb{R}^2}}\mathbb{E}_{\mathcal{W}}^x\Bigl[\Bigl(\frac{q^2}{2m}\int_{0}^{t}|{\delta_{\Lambda}}h(r)|^2dr\Bigr)^2\Bigr]\to0 \quad (\Lambda{\to}\infty).
\end{aligned}
\end{align}
Since $\displaystyle\sup_{r>0,{\Lambda}\in{(0,\infty]}}|h_{\Lambda}(r)|\le\frac{2{\pi}^2m}{m_b}$ uniformly for path and $x\in{\mathbb{R}^2}$, the convergence of the most right-hand side in \eqref{eq:conv delta} follows. Thus \eqref{eq:conv M} is proved.
\end{proof}
\end{lemma}
For simplicity, we denote $S_t^{\Lambda} - 2t E_{\Lambda}$ by $S_t^{\Lambda,ren}$. By Lemmas~\ref{lem:Est L} and \ref{lem:Est M}, we can obtain the following lemma.
\begin{lemma}\label{lem: Ren potential}
Let $p > 0$. Then we have 
\begin{align}
&\sup_{x\in\mathbb{R}^2, \Lambda\in(0,\infty]} \mathbb{E}_{\mathcal{W}}^x \Bigl[ e^{p S_t^{\Lambda,ren}} \Bigr] 
\le \exp \left(mt\left(\frac{4\pi^2p}{m_b}\right)^2+ \frac{2\pi p}{m_b} \right), \label{eq:b'dd S} \\
&\sup_{x\in\mathbb{R}^2} \mathbb{E}_{\mathcal{W}}^x \Bigl[ \Bigl| e^{S_t^{\Lambda,ren}} - e^{S_t^{\infty,ren}} \Bigr|^p \Bigr] 
\to 0 \qquad (\Lambda\to\infty). \label{eq:conv S}
\end{align}
\begin{proof}
Using the Schwarz inequality, we obtain \eqref{eq:b'dd S} from \eqref{eq:b'dd L} and \eqref{eq:b'dd M}, \eqref{eq:conv S} from \eqref{eq:conv L} and \eqref{eq:conv M}, respectively.   
\end{proof}
\end{lemma}
From now on, we write $S_t^{\infty,ren}$ by $S_t^{ren}$. Then we can show the following theorem by applying the result of \cite{GHL2014} with $d=2$ instead of $d=3$.
\begin{theorem}\label{thm: Ren Hamiltonian}
There exists a self-adjoint operator $H_{N}^{ren}$ on $\mathcal{F}_{N}$ such that 
\begin{equation}
\mathrm{s}\text{-}\lim_{\Lambda\to\infty}
e^{-t(H_{N}^{\Lambda}-2E_{\Lambda})}
=
e^{-tH_{N}^{ren}}.    
\end{equation}
\begin{proof}
The proof is the same as that of \cite[Theorem 2.2]{GHL2014}.
\end{proof}
\end{theorem}
\subsection{Feynman-Kac formula without UV cutoff}
In this subsection, we derive the FKF of $e^{-tH_{N}^{ren}}$. The proof is a slight modification of 

\cite[Theorem 2.1]{HM2024}.
\begin{theorem}\label{thm:FKF of Ren}
Let $t\ge0$. For $\Phi,\Psi\in{\mathcal{F}_N}$, we have 
\begin{equation}\label{eq:FKF ren}
(\Phi,e^{-tH_{N}^{ren}}\Psi)=\int_{\mathbb{R}^2}\mathbb{E}_{\mathcal{W}}^{x}\left[e^{-\int_0^{t}
V(B_{\frac{s}{m}}){ds}}e^{S_t^{ren}}\left(\Phi(B_0),F_{\frac{t}{2}}(U_t^{+})F_{\frac{t}{2}}(U_t^{-})^{*}\Psi(B_{\frac{t}{m}})\right)_{\mathcal{F}_b}\right]dx,
\end{equation}
where
\begin{equation}
U_t^{+}(k)=-\frac{1}{\sqrt{2}}\int_{0}^{t}\frac{1}{\sqrt{\omega(k)}}e^{-ik{\cdot}B_{\frac{s}{m}}}e^{-s\omega(k)}ds,\;\;
U_t^{-}(k)=-\frac{1}{\sqrt{2}}\int_{0}^{t}\frac{1}{\sqrt{\omega(k)}}e^{-ik{\cdot}B_{\frac{s}{m}}}e^{-(t-s)\omega(k)}ds.
\end{equation}
\begin{proof}
For $\Lambda\in{(0,\infty)}$, we have 
\begin{equation}\label{eq:FKF ren finite}
(\Phi,e^{-t(H_{N}^{\Lambda}-2E_{\Lambda})}\Psi)=\int_{\mathbb{R}^2}\mathbb{E}_{\mathcal{W}}^{x}\left[e^{-\int_0^{t}
V(B_{\frac{s}{m}}){ds}}e^{S_t^{\Lambda, ren}}\left(\Phi(B_0),F_{\frac{t}{2}}(U_t^{+,\Lambda})F_{\frac{t}{2}}(U_t^{-,\Lambda})^{*}\Psi(B_{\frac{t}{m}})\right)_{\mathcal{F}_b}\right]dx.
\end{equation}
For $\Lambda\in{(0,\infty)}$, we write the integrand of FKF by
\begin{align}
P_{\Lambda}(x)=\mathbb{E}_{\mathcal{W}}^{x}\left[e^{-\int_0^{t}
V(B_{\frac{s}{m}}){ds}}e^{S_t^{\Lambda, ren}}\left(\Phi(B_0),F_{\frac{t}{2}}(U_t^{+,\Lambda})F_{\frac{t}{2}}(U_t^{-,\Lambda})^{*}\Psi(B_{\frac{t}{m}})\right)_{\mathcal{F}_b}\right]. 
\end{align}
From now on, we show that
\begin{align}\label{eq:L^1 P}
\lim_{\Lambda {\to} {\infty}}\|P_{\Lambda}-P_{\infty}\|_{L_1}=0.
\end{align}
Also, we write the operator-valued integral kernel by
\begin{align*}
K_{\Lambda,t}=
e^{S_t^{\Lambda, ren}}F_{\frac{t}{2}}(U_t^{+,\Lambda})F_{\frac{t}{2}}(U_t^{-,\Lambda})^{*},  
\end{align*}
By the Schwarz inequality, we have
\begin{align*}
\|P_{\Lambda} - P_{\infty}\|_{L^1}^2
&\le e^{2t\|V\|_{\infty}} \|\Phi\|_{\mathcal{F}_N}^2 \int_{\mathbb{R}^2} \left( \mathbb{E}_{\mathcal{W}}^x \left[ \|\Psi(B_{\frac{t}{m}})\| \, \|K_{\Lambda,t} - K_{\infty,t}\| \right] \right)^2 dx \\
&\le e^{2t\|V\|_{\infty}} \sup_{x \in \mathbb{R}^2} \biggl( \mathbb{E}_{\mathcal{W}}^x \left[ \|K_{\Lambda,t} - K_{\infty,t}\|^2 \right] \biggr) \|\Phi\|_{\mathcal{F}_N}^2 \|\Psi\|_{\mathcal{F}_N}^2 
\to 0 \qquad (\Lambda \to \infty).
\end{align*}
The convergence above follows from 
\[
\sup_{x \in \mathbb{R}^2} \mathbb{E}_{\mathcal{W}}^x \left[ \|K_{\Lambda,t} - K_{\infty,t}\| \right]  \to 0 \quad \text{as } \Lambda \to \infty,
\]
which can be verified by \eqref{eq: conv F} and \eqref{eq:conv S}. Thus \eqref{eq:L^1 P} follows, which implies that there exists a subsequence $(\Lambda_{l})_{l \in \mathbb{N}}$ such that $P_{\Lambda_{l}}(x) \to P_{\infty}(x)$ as $l \to \infty$ for a.e. $x \in \mathbb{R}^2$. Consequently, we obtain \eqref{eq:FKF ren} by substituting $\Lambda_{l}$ into \eqref{eq:FKF ren finite} and applying the dominated convergence theorem to the right-hand side.
\end{proof}
\end{theorem}
\section{Renormalization of 2D Semi-relativistic Nelson model}
We present the two-dimensional renormalized semi-relativistic Nelson Hamiltonian, whose existence is proved in \cite{HM2024}. First, we describe a Lévy process corresponding to the kinetic energy term of the semi-relativistic particle. Throughout this section, we suppose Assumption 1.1.
\subsection{Semi-relativistic subordinated Brownian motion}
We write the semi-relativistic function by
\begin{align*}
\psi_{c}(u)=\sqrt{2c^2 {u} + m^2 c^4 } - mc^2, \quad u\in{[0,{\infty})}.
\end{align*}
There exist a probability space $(\Omega,\mathcal{F},P)$ and a family of subordinators $(T_{\cdot}^c)_{c>0}$ on $(\Omega,\mathscr{F},P)$  such that
\begin{align*}
\mathbb{E}_{P}^{0}[e^{-uT_t^c}]=e^{-t\psi_c(u)},  \quad u\in{[0,{\infty})}.
\end{align*}
Then the compound process of the two independent random processes $(X_t^c)_{t\geq 0}=(B_{T_t^c})_{t\geq 0}$ defined on 
\\$({\mathscr{X}}\times{\Omega},\mathcal{B}(\mathscr{X})\otimes{\mathcal{F}},{\mathcal{W}^x}\otimes{P})$ satisfies 
\begin{align}\label{eq:characer of sub B.M.}
\mathbb{E}_{\mathcal{W}{\times}P}^{x,0}[e^{iu{\cdot}B_{T_{t}^c}}]=e^{-t\psi_c(|u|^2/2)}, \quad u\in{\mathbb{R}^2}.     
\end{align}
\begin{lemma}\label{lem conv X_t}
For $t\ge{0}$ and $n\in{\mathbb{N}}$, we have
\begin{align}\label{eq: conv X}
\lim_{c\to{\infty}}\sup_{x\in{\mathbb{R}}^2}\mathbb{E}_{\mathcal{W}{\times}P}^{x,0}\left[|X_{t}^{c}-B_{\frac{t}{m}}|^n\right]=0.
\end{align}
\begin{proof}
Let $t\ge{0}$ and $n\in{\mathbb{N}}$. By the Schwarz inequality we have                  
\begin{equation*}
\begin{aligned}
\sup_{x\in{\mathbb{R}}^2}\left(\mathbb{E}_{\mathcal{W}{\times}P}^{x,0}\left[|X_{t}^{c}-B_{\frac{t}{m}}|^n\right]\right)^2&\le \mathbb{E}_{\mathcal{W}{\times}P}^{0,0}\left[|X_{t}^{c}-B_{\frac{t}{m}}|^{2n}\right]\\
&=2^n n!\mathbb{E}_{P}^{0}\left[\left|T_t^c-\frac{t}{m}\right|^n\right]\to0 \quad (c\to{\infty}).
\end{aligned}   
\end{equation*}
The convergence follows from \cite[Corollary 2.5]{Sak2026}. Thus we obtain the lemma.
\end{proof}
\end{lemma}
By the Lévy-Khinchine formula and \eqref{eq:characer of sub B.M.}, the Lévy measure of $(X_t^c)_{t\ge0}$ is given by 
\begin{align}
\mu_c(dy)
=
\frac{m^{\frac32}c^{\frac32}}
{\sqrt{2}\,\pi^{\frac32}|y|^{\frac32}}
K_{\frac32}(mc|y|)\,dy, 
\quad y\in\mathbb{R}^2,
\end{align}
where $K_{\theta}$ is the modified Bessel function of the third kind with order $\theta>0$. Let $\nu_c$ be the Lévy measure of $(T_{t}^{c})_{t\ge0}$, which is explicitly given by
\begin{align*}
\nu_c(ds)=\frac{c}{\sqrt{2\pi}}\exp\left(-\frac{m^2c^2}{2}s\right)\frac{1}{s^{\frac{3}{2}}}\mathbbm{1}_{(0,\infty)}(s)ds.    
\end{align*}
Then we can give another representation of $\mu_{c}$ as follows:
\begin{align}\label{eq:mu_c another}
\mu_{c}(dy)=\int_{0}^{\infty}\frac{1}{2\pi s}e^{-\frac{|y|^2}{2s}}\nu_{c}(ds)dy.    
\end{align}
Fix $\theta>0$. Then there exists a constant $D_{\theta}>0$ such that
\begin{align}\label{eq:K_theta}
0 < K_\theta(r) \leqslant \begin{cases}
  \dfrac{D_\theta}{r^\theta}, & r \in (0, 1], \\[10pt]
  \dfrac{D_\theta}{r^{1/2}} \mathrm{e}^{-r}, & r \in (1,\infty).
\end{cases}    
\end{align}
We denote the density function of $\mu_{c}$ by $\rho_{c}$. By \eqref{eq:K_theta}, we see that 
\begin{align}
\label{eq:bound_rho_c}
\sup_{c>0}\rho_c(y)
\leq
\frac{D_{\frac{3}{2}}}{\sqrt{2}\,\pi^{\frac{3}{2}}}
\frac{1}{|y|^3}.
\end{align}
\quad We denote the jumps of $(X_t^c)_{t\geq 0}$ by
$\Delta X_t^c := X_t^c-X_{t-}^c$, where $X_{t-}^c := \lim_{s\uparrow t} X_s^c$.
Also, we define the set of non-zero jump times by
$J^c:=\left\{t>0\,\middle|\,\Delta X_t^c\neq 0\right\}$.
Since $(X_t^c)_{t\geq 0}$ is càdlàg, $J^c$ is at most countable for every $(\omega,\tau){\in}{\mathscr{X}\times{\Omega}}$.

We write the Poisson point measure associated with $(X_t^c)_{t\geq 0}$ by $N_c$, which is the random measure and given by the following formula:
\begin{align}\label{eq:countiong meas}
N_c(A) := \sum_{t\in J^c } \mathbbm{1}_A(t,\Delta X_t^{c}),
\quad
A \in \mathcal{B}\bigl([0,\infty)\times\mathbb{R}^{2}\bigr).    
\end{align}
Let $h(\cdot,\cdot):[0,\infty)\times\mathbb{R}^{2}\times{\mathscr{X}}\times{\Omega}\to{\mathbb{R}}$ be a measurable function. Then the Poisson integral of $h$ can be written as
\begin{align}\label{eq:Poisson integral}
\int_{(0,t]\times{B}}h(s,z){N_c(dsdz)}=\sum_{s\in{(0,t]\cap{J^c}}}h(s,\Delta{X_s^{c}})\mathbbm{1}_{B}(\Delta{X_s^{c}}),\quad B\in{\mathcal{B}\bigl(\mathbb{R}^{2}\bigr)}.  
\end{align}
For every $B\in{\mathcal{B}\bigl(\mathbb{R}^{2}\bigr)}$ with $\mu_{c}(B)<{\infty}$, $(N_c((0,t]{\times}B))_{t\ge0}$ is a Poisson process with intensity $\mu_{c}(B)$.
The random process $(\widetilde{N_{c}}((0,t]{\times}B))_{t\ge0}$ given by 
\begin{align}\label{eq:conpensated Poisson}
\widetilde{N_{c}}((0,t]{\times}B)=N_c((0,t]{\times}B)-t\mu_{c}(B), \quad t\ge0   
\end{align}
is a martingale. Suppose that $h$ is predictable and square integrable 
over $[0,t]\times\mathbb{R}^{2}\times{\mathscr{X}}\times{\Omega}$ with respect to $ds\otimes{\mu_{c}}\otimes{\mathcal{W}^x}\otimes{P}$ for $t\ge0$ and $x\in{\mathbb{R}^2}$. Then the random process $(\int_{(0,t]{\times}B}h(s,z)\widetilde{N_{c}}(dsdz))_{t\ge0}$ is a square integrable martingale and satisfies the It\^o isometry:
\begin{align}
\mathbb{E}_{\mathcal{W}{\times}P}^{x,0}\left[\Bigl|\int_{(0,t]{\times}B}h(s,z)\widetilde{N_c}(dsdz)\Bigr|^2\right]=\mathbb{E}_{\mathcal{W}{\times}P}^{x,0}\left[\int_{(0,t]{\times}B}|h(s,z)|^2\mu_{c}(dz)ds\right].    
\end{align}
By the Lévy--Itô decomposition, $(X_t^c)_{t\geq 0}$ admits the following
stochastic integral representation:
\begin{equation}\label{eq:decomposition of X}
\begin{aligned}
X_t^{c}
&=\int_{(0,t]}\int_{|z|\ge1} z\,N_c(dsdz)
+\int_{(0,t]}\int_{|z|<1} z\,\widetilde{N}_{c}(dsdz)\\
&=\int_{(0,t]\times\mathbb{R}^2} z\,\widetilde{N}_{c}(dsdz).
\end{aligned}
\end{equation}
The second equality follows from $\int_{|z|\ge1}z\mu_{c}(dz)=0$. In addition, we have
\begin{equation}\label{eq: |z|^2 mu}
\begin{aligned}
\int_{\mathbb{R}^2}|z|^2{\mu_c}(dz)&=\int_{\mathbb{R}^2}\int_{0}^{\infty}\frac{1}{2\pi s}|z|^2e^{-\frac{|z|^2}{2s}}\nu_{c}(ds)dz\\
&=\int_{0}^{\infty}\frac{c}{\sqrt{2\pi}}\exp(-\frac{m^2c^2}{2}s)\frac{1}{s^{\frac{1}{2}}}ds=\frac{2}{m}
\end{aligned}
\end{equation}
by \eqref{eq:mu_c another}. Thus we can confirm that $z$ is square integrable over $[0,t]\times\mathbb{R}^{2}\times{\mathscr{X}}\times{\Omega}$ with respect to $ds\otimes{\mu_{c}}\otimes{\mathcal{W}^x}\otimes{P}$ for all $t\ge0$ and $x\in{\mathbb{R}^2}$. 
\subsection{Renormalized Hamiltonian and Feynman-Kac formula}
This section explains the renormalizability of the semi-relativistic Nelson Hamiltonian and the FKF for its heat semigroup. 
For $\Lambda{\in}{(0,\infty)}$ we write the pair potential in FKF of $e^{-tH_{N}^{c,\Lambda}}$ by
\begin{align*}
S_t^{c,\Lambda}=\int_{0}^{t}\int_{0}^{t}W_{\Lambda}(X_r^{c}-X_{s}^{c},r-s)dsdr.    
\end{align*}
When a UV cutoff is imposed, the FKF is given as follows. 
\begin{proposition}
Let $t\ge0$ and $\Lambda\in(0,\infty)$.  For $\Phi,\Psi\in{\mathcal{F}_N}$, we have
\begin{equation}\label{eq:FKF rel finite}
(\Phi,e^{-tH_{N}^{c,\Lambda}}\Psi)=\int_{\mathbb{R}^2}\mathbb{E}_{\mathcal{W}\times{P}}^{x,0}\Bigl[e^{-\int_0^{t}
V(X_{t}^{c}){ds}}e^{S_t^{c,\Lambda}}({\Phi(X_0^c)},F_{\frac{t}{2}}(U_t^{+,c,\Lambda})F_{\frac{t}{2}}(U_t^{-,c,\Lambda})^{*}\Psi(X_t^c))_{\mathcal{F}_b}\Bigr]dx,
\end{equation}
where 
\begin{equation}
U_t^{+,c,\Lambda}(k)=-\frac{1}{\sqrt{2}}\int_{0}^{t}\frac{\widehat{\varphi_\Lambda}(k)}{\sqrt{\omega(k)}}e^{-ik{\cdot}X_s^c}e^{-s\omega(k)}ds,\;\;
U_t^{-,c,\Lambda}(k)=-\frac{1}{\sqrt{2}}\int_{0}^{t}\frac{\widehat{\varphi_\Lambda}(k)}{\sqrt{\omega(k)}}e^{-ik{\cdot}X_s^c}e^{-(t-s)\omega(k)}ds.
\end{equation}
\begin{proof}
See \cite[Theorem 3.7]{HM2024}.
\end{proof}
\end{proposition}
As in the non-relativistic case, we can obtain the renormalization energy by decomposing $S_t^{c,\Lambda}$. For $\Lambda\in{(0,\infty]}$, we set
\begin{align}\label{eq: h_c}
h_{c,\Lambda}(r,z)=\int_{0}^{r}2(e^{-ik{\cdot}z}-1)u_{\Lambda}^{c}(X_{r-}^{c}-X_{s}^{c},r-s)ds. \quad (r,z)\in{[0,\infty)}\times{\mathbb{R}^2},
\end{align}
where
\begin{align*}
u_{\Lambda}^{c}(x,t)=
\int_{\mathbb{R}^2}{\frac{|\widehat{\varphi_\Lambda}(k)|^2{e^{-ik{\cdot}x-|t|\omega(k)}}}{2\omega(k)}}\beta_{c}(k)dk \qquad {(x,t)\in{\mathbb{R}}^2\times{[0,\infty)}}.   
\end{align*}
We define the stochastic integral as follows.
\begin{align}\label{eq: M_{t}^{c}}
M_{t}^{c,\Lambda}=\int_{(0,t]}\int_{\mathbb{R}^2}h_{c,\Lambda}(r,z)\widetilde{N_{c}}(drdz).    
\end{align}
We also consider the Lebesgue integral such that
\begin{align}\label{eq: L_{t}^{c}}
L_{t}^{c,\Lambda}=\int_{0}^{t}2u_{\Lambda}^c(X_{t}^{c}-X_{s}^{c},t-s)ds.   
\end{align}
By \cite[Lemma 6.5]{HM2024}, for each $\Lambda\in(0,\infty)$, the following decomposition of $S_{t}^{c,\Lambda}$ holds:
\begin{align}
S_{t}^{c,\Lambda}
&= M_{t}^{c,\Lambda}
- L_{t}^{c,\Lambda}
+ 2tE_{\Lambda}^{c}.
\end{align}
We evaluate $M_{t}^{c,\Lambda}$ and $L_{t}^{c,\Lambda}$. 
\begin{lemma}\label{eq: Est L^c}
Let $t\ge0$. Then (i)--(iv) hold.
\begin{enumerate}
\item[\textup{(i)}] Let $p>0$. We have
\begin{align}
&\sup_{\substack{x\in\mathbb R^2,\ \Lambda\in(0,\infty]\\ c>0}} \mathbb{E}_{\mathcal{W}\times P}^{x,0} \Bigl[ e^{\pm p L_t^{c,\Lambda}} \Bigr] \le e^{\frac{2\pi p}{m_b}}, \label{eq:b'dd L^c} \\
&\sup_{x\in\mathbb{R}^2, c>0} \mathbb{E}_{\mathcal{W}\times P}^{x,0} \Bigl[ \Bigl| e^{\pm L_t^{\Lambda}} - e^{\pm L_t^{c,\infty}} \Bigr|^p \Bigr] \to 0 \qquad (\Lambda\to\infty). \label{eq:conv L^c}    
\end{align}

\item[\textup{(ii)}] Let $p\ge2$. Then there exists $c_p>0$, depending solely on $p$, such that
\begin{gather}
\sup_{\substack{x\in\mathbb R^2,\ \Lambda\in(0,\infty]\\ c>0}} \mathbb{E}_{\mathcal{W}\times P}^{x,0} \Bigl[ |M_t^{c,\Lambda}|^p \Bigr] \le c_p\left(
\frac{t^{p/2}}{m_b^{p/2}}
+
\frac{t}{m_b^{p-1}}
\right), \label{eq:b'dd M^c}\\
\sup_{x\in\mathbb{R}^2, c>0} \mathbb{E}_{\mathcal{W}\times P}^{x,0} \Bigl[ \Bigl| M_t^{c,\Lambda} - {M_t^{c,\infty}} \Bigr|^p \Bigr] \to 0 \qquad (\Lambda\to\infty).
\end{gather}

\item[\textup{(iii)}] There exists a universal constant $K>0$ such that 
\begin{align}\label{eq: b'dd expM^c}
\sup_{\substack{x\in\mathbb R^2,\ \Lambda\in(0,\infty]\\ c>0}} \mathbb{E}_{\mathcal{W}\times P}^{x,0} \Bigl[ e^{p M_t^{c,\Lambda}} \Bigr] \le  
2\exp\Bigl(
\frac{2Kp^2t}{m_b}e^{\frac{8\pi p}{m_b}}\Bigr),
\end{align}
for $p>0$. In particular, we have 
\begin{align}\label{eq: conv expM^c}
\sup_{x\in\mathbb{R}^2, c>0} \mathbb{E}_{\mathcal{W}\times P}^{x,0} \Bigl[ \Bigl| e^{M_t^{c,\Lambda}} - e^{M_t^{c,\infty}} \Bigr|^p \Bigr] \to 0 \qquad (\Lambda\to\infty). 
\end{align}

\item[\textup{(iv)}] Let $p>0$. Denote $S_{t}^{c,\Lambda}-2tE_{\Lambda}^{c}$ by $S_{t}^{c,\Lambda,ren}$. Then we have
\begin{align}\label{eq: b'dd expS^c}
\sup_{\substack{x\in\mathbb R^2,\ \Lambda\in(0,\infty]\\ c>0}}\mathbb{E}_{\mathcal{W}\times P}^{x,0}\Bigl[ e^{p S_t^{c,\Lambda,ren}} \Bigr] \le  
\sqrt{2}\exp\Bigl(
\frac{4Kp^2t}{m_b}e^{\frac{16\pi p}{m_b}}+\frac{2\pi p }{m_b}\Bigr).
\end{align}
Also, it follows that
\begin{align}\label{eq:conv expS^c} 
\sup_{x\in\mathbb{R}^2, c>0} \mathbb{E}_{\mathcal{W}\times P}^{x,0} \Bigl[ \Bigl| e^{S_t^{c,\Lambda,ren}} - e^{S_t^{c,\infty,ren}} \Bigr|^p \Bigr] \to 0 \qquad (\Lambda\to\infty).     
\end{align} 
\end{enumerate}
\end{lemma}

\begin{proof}
\textup{(i)}\ The proof is the same as that of Lemma~\ref{lem:Est L}.
\textup{(ii)} and \textup{(iii)}\ Combine the bound~\eqref{eq:bound_rho_c} and the computation~(5.6) in the proof of \cite[Lemma 5.1-(ii)]{HM2024}. The rest of the proof is exactly the same as that of \cite[Lemma 5.1-(ii)]{HM2024} for \textup{(ii)} and \cite[Lemma 5.1-(iii)]{HM2024} for \textup{(iii)}.
\textup{(iv)}\ Use the Schwarz inequality. The bound~\eqref{eq: b'dd expS^c} follows from \eqref{eq:b'dd L^c} and \eqref{eq: b'dd expM^c}, and \eqref{eq:conv expS^c} follows from \eqref{eq:conv L^c} and \eqref{eq: conv expM^c}.
\end{proof}
Let $t>0$.
By the argument of Remark~\ref{rem: Est U}, we see that
\begin{equation}\label{eq b'dd FF* c}
\sup_{x\in{\mathbb{R}^2},c>0}\left\| F_{\frac{t}{2}}(U_t^{+,c,\Lambda}) F_{\frac{t}{2}}(U_t^{-,c,\Lambda})^* \right\| 
\le 
2 \exp \biggl(\frac{16\pi^2}{m_b^2} \left(1\vee\frac{2}{t}\right)(1+t^2) \biggr)
\end{equation}
uniformly with respect to paths on $\mathscr{X}\times{\Omega}$. Also, we have
\begin{align}\label{eq: conv F c}
\sup_{x \in \mathbb{R}^2,c>0} \mathbb{E}_{\mathcal{W}\times P}^{x,0} \left[ \left\| F_{\frac{t}{2}}(U_t^{+,c,\Lambda})F_{\frac{t}{2}}(U_t^{-,c,\Lambda})^* - F_{\frac{t}{2}}(U_t^{+,c,\infty})F_{\frac{t}{2}}(U_t^{-,c,\infty})^* \right\|^p \right] \to 0 \qquad (\Lambda \to \infty),
\end{align}
for all $p>0$, by the same way as \eqref{eq: conv F}. 

\quad We discuss the renormalizability of the Hamiltonian and the Feynman--Kac formula (FKF) for its heat semigroup. By \cite[Corollary 2.8]{HM2024}, for each $c>0$, there exists a unique self-adjoint operator $H_{N}^{c,ren}$ on $\mathcal{F}_{N}$ such that
\begin{align}\label{eq:conv rel-Hamiltonian}
\mathrm{s}\text{-}\lim_{\Lambda\to\infty}
e^{-t(H_{N}^{c,\Lambda}-2E_{\Lambda}^{c})}
=
e^{-tH_{N}^{c,ren}}.
\end{align}
We write $S_{t}^{c,\infty,ren}=S_{t}^{c,ren}$. Then we can obtain the FKF of $e^{-tH_{N}^{c,ren}}$.
\begin{proposition}\label{prop: FKF H_c^re}
Let $t\ge0$. For $\Phi,\Psi\in{\mathcal{F}_N}$, we have 
\begin{equation}\label{eq:FKF rel-ren}
(\Phi,e^{-tH_{N}^{c,ren}}\Psi)=\int_{\mathbb{R}^2}\mathbb{E}_{\mathcal{W}\times{P}}^{x,0}\left[e^{-\int_0^{t}
V(X_{s}^{c}){ds}}e^{S_t^{c,ren}}\left(\Phi(X_{0}^{c}),F_{\frac{t}{2}}(U_t^{+,c})F_{\frac{t}{2}}(U_t^{-,c})^{*}\Psi(X_{t}^{c})\right)_{\mathcal{F}_b}
\right]dx,
\end{equation}
where
\begin{equation}
U_t^{+,c}(k)=-\frac{1}{\sqrt{2}}\int_{0}^{t}\frac{1}{\sqrt{\omega(k)}}e^{-ik{\cdot}X_{s}^{c}}e^{-s\omega(k)}ds,\;\;
U_t^{-,c}(k)=-\frac{1}{\sqrt{2}}\int_{0}^{t}\frac{1}{\sqrt{\omega(k)}}e^{-ik{\cdot}X_{s}^{c}}e^{-(t-s)\omega(k)}ds.
\end{equation}
\end{proposition}
\begin{proof}    
See \cite[Theorem 2.1]{HM2024}.
\end{proof}
By using this FKF, we confirm that $H_{N}^{c,ren}$ is bounded from below uniformly in $c>0$.
\begin{corollary}\label{cor: b'dd of ren-rel Hamiltonian}
Let $t\ge0$. Then we have 
\begin{align}\label{eq: b'dd e^{-tHc}}
\sup_{c>0}\left\| e^{-t H_N^{c, ren}} \right\| 
\le 2^{\frac{3}{2}} e^{t \|V\|_\infty} 
\exp \!\left[ 
    \left( \frac{32}{t} \wedge 16 \right) \frac{(1 + t^2) \pi}{m_b^2} 
    + \frac{4 \pi}{m_b} 
    + \frac{16 K t}{m_b} e^{\frac{32 \pi }{m_b}} 
\right].
\end{align}
\begin{proof}
We write the constant in the right-hand side the constant of \eqref{eq: b'dd e^{-tHc}} by $C_{t}$.  Let $\Psi{\in}{\mathcal{F}_{N}}$ be arbitrary. By Proposition~\ref{prop: FKF H_c^re} and the Schwarz inequality, we have 
\begin{align*}
(\Psi,e^{-t H_N^{c, ren}}\Psi)&\le e^{2t\|V\|_{\infty}}\|\Psi\|_{\mathcal{F}_{N}}\int_{\mathbb{R}^2}\mathbb{E}_{\mathcal{W}{\times}{P}}^{x,0}\Bigl[e^{2S_t^{c,ren}}\Bigl]\mathbb{E}_{\mathcal{W}{\times}{P}}^{x,0}\Big[\|F_{\frac{t}{2}}(U_t^{+,c})F_{\frac{t}{2}}(U_t^{-,c})^{*}\Psi(X_{t}^{c})\|_{\mathcal{F}_b}^{2}\Bigr]dx.\\ 
&\le C_{t}\|\Psi\|_{\mathcal{F}_{N}}\int_{\mathbb{R}^2}\mathbb{E}_{\mathcal{W}{\times}{P}}^{x,0}\Big[\|\Psi(X_{t}^{c})\|_{\mathcal{F}_b}^{2}\Bigr]dx=C_{t}\|\Psi\|_{\mathcal{F}_{N}}^2.
\end{align*}
In the second inequality, we used \eqref{eq: b'dd expS^c} and \eqref{eq b'dd FF* c}. Thus we obtain \eqref{eq: b'dd e^{-tHc}}.
\end{proof}
\end{corollary}
\section{Non-relativistic limit of renormalized semi-relativistic Nelson Hamiltonian}
In this section, we investigate the non-relativistic limit of $e^{-tH_N^{c,ren}}$ by using Theorem~\ref{thm:FKF of Ren} and Proposition~\ref{prop: FKF H_c^re}. The main difficulty lies in proving the convergence of the martingale $M_t^{c,\infty}$ to $M_t^{\infty}$. Throughout this section, we impose Assumption 1.2.

\subsection{Convergence of the martingale in renormalized FKF}
Let $p\in{\mathbb{N}}$. The goal of this subsection is to show that
\begin{align}\label{eq conv Mc to M}
\lim_{c{\to}\infty}\sup_{x\in{\mathbb{R}^2}}\mathbb{E}_{\mathcal{W}{\times}{P}}^{x,0}\bigl[|e^{M_t^{c,\infty}}-e^{M_{t}^{\infty}}|^p\bigr]=0.
\end{align}
First, we show $\displaystyle{\sup_{x\in{\mathbb{R}^2}}}\mathbb{E}_{\mathcal{W}\times P}^{x,0}
\left[
\left|M_t^{c,\infty}-M_t^\infty\right|^2
\right]\to0$ as $c\to\infty$ to show \eqref{eq conv Mc to M}.  We have
\begin{align}
\mathbb{E}_{\mathcal{W}\times P}^{x,0}
\left[
\left|M_t^{c,\infty}-M_t^\infty\right|^2
\right]
\leq
6\left(\sum_{j=1}^2 I_j^c(x)+\sum_{j=3}^{5}I_j^{c,N}(x)+I_6^{N}(x)\right),
\end{align}
where
\begin{align*}
&I_1^c(x)
= \mathbb{E}_{\mathcal{W}\times P}^{x,0}\left[
\left|
\int_{(0,t]\times\mathbb{R}^2}
\int_{\mathbb{R}^2}
\int_0^r
\left(e^{-ik\cdot z}-1\right)
\frac{e^{-(r-s)\omega(k)}}{\omega(k)}
\left(\beta_c(k)-\beta(k)\right)
e^{-ik{\cdot}(X_{r-}^c-X_s^c)}
dkds
\widetilde{N}_c(drdz)
\right|^2
\right],\\
&I_2^c(x)
= \mathbb{E}_{\mathcal{W}\times P}^{x,0}\left[
\left|
\int_{(0,t]\times\mathbb{R}^2}
\int_{\mathbb{R}^2}
\int_0^r
\left(e^{{-ik\cdot}z}-1+ik{\cdot}z\right)
\frac{e^{-(r-s)\omega(k)}}{\omega(k)}
\beta(k)
e^{-ik{\cdot}(X_{r-}^c-X_s^c)}
dkds
\widetilde{N}_c(drdz)
\right|^2
\right],\\
&I_3^{c,N}(x)
=\mathbb{E}_{\mathcal{W}\times P}^{x,0}\left[
\left|
\int_{(0,t]\times\mathbb{R}^2}
z\cdot h_c(r)\,\widetilde{N}_c(drdz)
-
\sum_{j=1}^{N}
\int_{(t_{j-1},t_j]\times\mathbb{R}^2}
z{\cdot}h_c(t_{j-1})\,\widetilde{N}_c(drdz)
\right|^2
\right],\\
&I_4^{c,N}(x)
=\mathbb{E}_{\mathcal{W}\times P}^{x,0}\left[
\left|
\sum_{j=1}^{N}
\int_{(t_{j-1},t_j]\times\mathbb{R}^2}
z{\cdot}h_c(t_{j-1})\,\widetilde{N}_c(drdz)
-
\sum_{j=1}^{N}
h_c(t_{j-1})
\cdot(B_{\frac{t_j}{m}}-B_{\frac{t_{j-1}}{m}})\right|^2
\right],\\
&I_5^{c,N}(x)
=\mathbb{E}_{\mathcal{W}\times P}^{x,0}\left[
\left|
\sum_{j=1}^{N}
h_{c}(t_{j-1})
\cdot(B_{\frac{t_j}{m}}-B_{\frac{t_{j-1}}{m}})
-
\sum_{j=1}^{N}
h(t_{j-1})
\cdot(B_{\frac{t_j}{m}}-B_{\frac{t_{j-1}}{m}})\right|^2
\right]\\
&I_6^{N}(x)
=\mathbb{E}_{\mathcal{W}}^{x}\left[\left|
\sum_{j=1}^{N}
h(t_{j-1})
{\cdot}(B_{\frac{t_j}{m}}-B_{\frac{t_{j-1}}{m}})
-
\int_{0}^{t}h(r)
{\cdot}dB_{\frac{r}{m}}\right|^2
\right],
\end{align*}
where $t_j=tj/N\;(j=0,...,N)$. Also, we denote 
\begin{align*}
h_{c}(r) = \int_{0}^r 2\nabla_x{\cdot} u_{\infty} \!\left(X_{r-}^c-X_s^c, \, r-s \right) ds,  
\end{align*}
where $u_{\infty}$ is given in \eqref{eq:u}. We also write $h$ by $h_{\infty}$ in \eqref{eq:integrand of B.M int}.
\begin{lemma}
We have $\displaystyle{\sup_{x\in{\mathbb{R}^2}}}I_{1}^{c}(x)\to{0}$ as $c\to{\infty}$. 
\begin{proof}
We set 
\begin{align*}
\xi_{c}(z,r)=\int_{\mathbb{R}^2}
\int_0^r
\left(e^{-ik\cdot z}-1\right)
\frac{e^{-(r-s)\omega(k)}}{\omega(k)}
\left(\beta_c(k)-\beta(k)\right)
e^{-ik{\cdot}(X_{r-}^c-X_s^c)}
dkds.    
\end{align*}
By the It\^o isometry, we have
\begin{equation}\label{I_1}
I_1^c(x)
=\mathbb{E}_{\mathcal{W}\times P}^{x,0}\left[
\left|
\int_{(0,t]\times\mathbb{R}^2}
\xi_{c}(z,r)
\widetilde{N}_c(drdz)
\right|^2\right]
=\mathbb{E}_{\mathcal{W}\times P}\left[
\int_{(0,t]\times\mathbb{R}^2}
\left|
\xi_{c}(z,r)\right|^2
dr\mu_{c}(dz)
\right].
\end{equation} 
Here, we set $\mathbb{E}_{\mathcal{W}\times P}^{0,0}[\cdots]=\mathbb{E}_{\mathcal{W}\times P}[\cdots]$.  We have
\begin{align}\label{eq: xi}
|\xi_{c}(z,r)|\le2\int_{\mathbb{R}^2}
\frac{1}{\omega(k)^2}
\left|\beta_c(k)-\beta(k)\right|
dkds.
\end{align}
Since we have 
\begin{align*}    
\frac{1}{\omega(k)^2}
\left|\beta_c(k)-\beta(k)\right|
\le\frac{2}{\omega(k)^3},
\end{align*}
and the right-hand side above is integrable, we obtain
$\xi_c(z,r)\to 0$ as $c\to\infty$ for each $(z,r,\omega,\gamma)\in{\mathbb{R}^2{\times}[0,\infty){\times}{\mathscr{X}}{\times}{\Omega}}$ by the dominated convergence theorem. Furthermore, by using the inequality
$|e^{-ik\cdot z}-1|\le 2|z|^a|k|^a$
($k,z\in\mathbb{R}^2$, $a\in[0,1)$), we have
\begin{align}\label{eq:b'dd xi 2}
\sup_{r,c>0}|\xi_{c}(z,r)|\le\frac{4\pi}{m_b^2}\left(1
{\wedge}\frac{|z|^a{m_b}^{a}}{1-a}\right)
\quad{(z,\omega,\gamma)\in{\mathbb{R}^2}{\times}{\mathscr{X}}{\times}{\Omega}},
\end{align}
for all $a\in{(0,1)}$.  
Since we have the bound \eqref{eq:bound_rho_c}, we can evaluate the right-hand side of 
\eqref{I_1} as follows:
\begin{align}\label{eq: b'dd integral xi}
\mathbb{E}_{\mathcal{W}\times P}\left[
\int_{(0,t]\times\mathbb{R}^2}
\left|
\xi_{c}(z,r)\right|^2
dr\mu_{c}(dz)
\right]
\le
\frac{D_{\frac32}}{\sqrt{2}\pi^{\frac32}}\mathbb{E}_{\mathcal{W}\times P}\left[
\int_{(0,t]\times\mathbb{R}^2}
\left|
\xi_{c}(z,r)\right|^2
\frac{1}{|z|^3}drdz
\right].
\end{align}
Choose $a\in(1/2,1)$. Then we obtain
\begin{align}\label{compute}
\frac{D_{\frac32}}{\sqrt{2}\pi^{\frac32}}
\int_{\mathbb{R}^2}
\left(
1\wedge
\frac{|z|^{2a} m_b^{2a}}{(1-a)^2}
\right)
\frac{1}{|z|^3}dz
=\frac{D_{\frac32}}{\sqrt{2}\pi^{\frac32}}{\cdot}\frac{8\pi a}{2a-1}{\cdot}\frac{m_b}{(1-a)^{1/a}}.
\end{align}
We can see that the right-hand side of \eqref{eq: b'dd integral xi} 
converges to $0$ as $c\to{\infty}$ by \eqref{eq:b'dd xi 2}, \eqref{compute} and the dominated convergence theorem. 
Thus we obtain the lemma.
\end{proof}
\end{lemma}
\begin{lemma}
We have $\displaystyle{\sup_{x\in{\mathbb{R}^2}}}I_{2}^{c}(x)\to{0}$ as $c\to{\infty}$.    
\begin{proof}
By the It\^o isometry and the inequality $|e^{-ik{\cdot}z}-1+ik{\cdot}z|\le{3}|k|^{1+a}|z|^{1+a}$ ($k,z\in\mathbb{R}^2$, $a\in[0,1)$), we have
\begin{equation}\label{eq: I_3 ineq}
\begin{aligned}
\sup_{x\in{\mathbb{R}^2}}I_{2}^{c}(x)
&=
\mathbb{E}_{\mathcal{W}\times P}\left[
\int_{(0,t]\times\mathbb{R}^2}
\left|\int_{\mathbb{R}^2}
\int_0^r
\left(e^{{-ik\cdot}z}-1+ik{\cdot}z\right)
\frac{e^{-(r-s)\omega(k)}}{\omega(k)}
\beta(k)
e^{-ik{\cdot}(X_r^c-X_s^c)}
dkds\right|^2
\mu_{c}(dz)dr
\right]\\
&\le
9t\left(\int_{\mathbb{R}^2}|z|^{2+2a}\mu_{c}(dz)\right)
\left(\int_{\mathbb{R}^2}\frac{|k|^{1+a}}{\omega(k)^2}\beta(k)dk\right)^2
\end{aligned}    
\end{equation}
for all $a\in{[0,1)}$. Let $a\in{(0,1)}$ be fixed. By \eqref{eq:mu_c another}, we have
\begin{align*}
\int_{\mathbb{R}^2}|z|^{2+2a}\mu_{c}(dz)=2^{1+a}\Gamma(a+2)\int_{0}^{\infty}s^{1+a}\nu_{c}(ds)=\frac{2^{1+2a}\Gamma(a+\frac{1}{2})\Gamma(a+2)}
{\sqrt{\pi}m^{2a+1}c^{2a}}.   
\end{align*}
We also have
\begin{align*}
\int_{\mathbb{R}^2}\frac{|k|^{1+a}}{\omega(k)^2}\beta(k)dk 
&=2\pi\int_{0}^{\infty}\frac{r^{2+a}}{r^2+m_b^2}\frac{2}{r^2+2\sqrt{r^2+m_b^2}}dr\\
&\le 2\pi \int_{0}^{1} \frac{1}{(r^2+m_b^2)^{\frac32}}dr
+4\pi \int_{1}^{\infty} \frac{1}{r^{2-a}}dr
=2\pi\left(\frac{1}{m_b^2}+\frac{2}{1-a}\right).
\end{align*}
Thus the most right-hand side of \eqref{eq: I_3 ineq} converges to $0$ as $c\to{\infty}$, and the proof is completed.
\end{proof}
\end{lemma}
\begin{lemma}
We have $\displaystyle\sup_{x\in{\mathbb{R}^2},c>0}I_{3}^{c,N}(x)\to{0}$ as $N\to{\infty}$.
\end{lemma}
\begin{proof}
We have
\begin{equation}
I_{3}^{c,N}(x)\label{eq: I_4}
=\mathbb{E}_{\mathcal{W}\times P}^{x,0}\left[
\left|
\sum_{j=1}^{N}\int_{(t_{j-1},t_{j}]\times\mathbb{R}^2}
z\cdot (h_{c}(r)-h_{c}(t_{j-1}))\,\widetilde{N}_c(drdz)
\right|^2
\right].
\end{equation}
We shall evaluate $|h_c(r)-h_c(t_{j-1})|$ $(r\in{[t_{j-1},t_{j}]}\; 1\le j \le N)$. It is dominated by
the following three terms:
\begin{align}\label{eq:three}
|h_c(r)-h_c(t_{j-1})| \le P_1^{c}(r)+P_2^{c}(r)+P_3^{c}(r),
\end{align}
where
\begin{align*}
P_1^{c}(r) &=
\left|\int_{\mathbb{R}^2}\int_{t_{j-1}}^{r} -ik
\frac{e^{-(r-s)\omega(k)}}{\omega(k)}\beta(k)
e^{-ik\cdot(X_{r-}^c-X_s^c)}dkds\right| \\
P_2^{c}(r) &=
\left|\int_{\mathbb{R}^2}\int_{0}^{t_{j-1}} -ik
\left(e^{-(r-s)\omega(k)}-e^{-(t_{j-1}-s)\omega(k)}\right)
\frac{\beta(k)}{\omega(k)}e^{-ik\cdot(X_{r-}^c-X_s^c)}dkds\right| \\
P_3^{c}(r) &=
\left|\int_{\mathbb{R}^2}\int_{0}^{t_{j-1}} -ik
\frac{e^{-(t_{j-1}-s)\omega(k)}}{\omega(k)}
\beta(k)
\left(e^{-ik\cdot(X_{r-}^c-X_s^c)}-e^{-ik\cdot(X_{t_{j-1}-}^c-X_s^c)}\right)dkds
\right|.
\end{align*}
First, we evaluate the first term of the right-hand side of \eqref{eq:three}.
Let $\alpha{\in}{(0,1)}$ be fixed. By using the inequality $1-e^{-x}\le x^{\alpha}$ $(x\ge0)$, we obtain that
\begin{align}\label{e4q: first}
&\left|\int_{\mathbb{R}^2}\int_{t_{j-1}}^{r}-ik
\frac{e^{-(r-s)\omega(k)}}{\omega(k)}\beta(k)
e^{-ik{\cdot}(X_{r-}^c-X_s^c)}dkds\right| \nonumber\\
&\le
\int_{\mathbb{R}^2}\int_{t_{j-1}}^{r}|k|\frac{e^{-(r-s)\omega(k)}}{\omega(k)}   
\beta(k)dk\nonumber\\
&\le
\int_{\mathbb{R}^2}|k|\frac{1-e^{-(r-t_{j-1})\omega(k)}}{\omega(k)^2}   
\beta(k)dk\nonumber\\
&\le
\int_{\mathbb{R}^2}
(r-t_{j-1})^{\alpha}
\frac{|k|}{\omega(k)^{2-\alpha}}   
\beta(k)dk \nonumber\\
&=\frac{2\pi t^{\alpha}}{N^{\alpha}}
\int_{0}^{\infty}
\frac{r^2}{(r^2+m_b^2)^{\frac{2-\alpha}2}}
\cdot\frac{2m^2}{2m^2\sqrt{r^2+m_b^2}+r^2} dr \nonumber\\
&\le\frac{2\pi t^{\alpha}}{N^{\alpha}}
\left(\int_{0}^{1}\frac{2}{(r^2+m_b^2)^{\frac{2-\alpha}2}}dr
+\int_{1}^{\infty}\frac{2}{r^{2-\alpha}}dr\right)
=\frac{4\pi t^{\alpha}}{N^{\alpha}}\left(\frac{1}{m_b^{2-\alpha}}+\frac{1}{1-\alpha}\right).
\end{align}
Next we estimate the second term. We have
\begin{align}\label{eq: second}
&\left|\int_{\mathbb{R}^2}\int_{0}^{t_{j-1}}-ik
({e^{-(r-s)\omega(k)}}-{e^{-(t_{j-1}-s)\omega(k)}})
\frac{\beta(k)}{\omega(k)} \nonumber
e^{-ik{\cdot}(X_{r-}^c-X_s^c)}dkds\right|\\
&\le \int_{\mathbb{R}^2} |k|\frac{\beta(k)}{\omega(k)^2} (1-e^{-(r-t_{j-1})\omega(k)})dk\nonumber\\
&\le \int_{\mathbb{R}^2} 
(r-t_{j-1})^{\alpha}
\frac{|k|}{\omega(k)^{2-\alpha}}   
\beta(k)dk
\le \frac{4\pi t^{\alpha}}{N^{\alpha}}\left(\frac{1}{m_b^{2-\alpha}}+\frac{1}{1-\alpha}\right).
\end{align}  
By the It\^o isometry and independence of increments of L\'{e}vy process, it follows that
\begin{align}\label{1,2}
&\mathbb{E}_{\mathcal{W}\times P}^{x,0}\left[\left|\sum_{j=1}^{N}\int_{(t_{j-1},t_{j}]\times\mathbb{R}^2}
z\cdot (P_{1}^{c}(r)+P_{2}^{c}(r))\,\widetilde{N}_c(drdz)\right|^2\right]\nonumber\\
&\le 2\mathbb{E}_{\mathcal{W}\times P}^{x,0}\left[\sum_{j=1}^{N}\int_{(t_{j-1},t_{j}]\times\mathbb{R}^2}
|z|^2 (\left|P_{1}^{c}(r)\right|^2+\left|P_{2}^{c}(r)\right|^2) dr\mu_c(dz)\right] \nonumber\\
&\le 16\pi t^{\alpha}\left(\frac{1}{m_b^{2-\alpha}}+\frac{1}{1-\alpha}\right)\mathbb{E}_{\mathcal{W}\times P}^{x,0}\left[\sum_{j=1}^{N}\int_{(t_{j-1},t_{j}]\times\mathbb{R}^2}
|z|^2 (\left|P_{1}^{c}(r)\right|+\left|P_{2}^{c}(r)\right|) dr\mu_c(dz)\right] \nonumber\\
&\le
\frac{256\pi^2 t^{2\alpha+1}}{N^{\alpha}}\left(\frac{1}{m_b^{2-\alpha}}+\frac{1}{1-\alpha}\right)^2.
\end{align}
In the third inequality, we used \eqref{eq: |z|^2 mu}, \eqref{e4q: first} and \eqref{eq: second}. We also used \eqref{e4q: first} and \eqref{eq: second} in the second inequality. Finally, we calculate third term. By the It\^o isometry and independence of increments of L\'{e}vy process, we have
\begin{align}\label{eq: third}
&\mathbb{E}_{\mathcal{W}\times P}^{x,0}\left[\left|\sum_{j=1}^{N}\int_{(t_{j-1},t_{j}]\times\mathbb{R}^2}
z\cdot P_{3}^{c}(r)\,\widetilde{N}_c(drdz)\right|^2\right]\nonumber\\ 
&=\mathbb{E}_{\mathcal{W}\times P}^{x,0}\left[\sum_{j=1}^{N}\int_{(t_{j-1},t_{j}]\times\mathbb{R}^2}
\left|z\cdot P_{3}^{c}(r)\right|^2dr\mu_c(dz)\right] \nonumber
\\
&=\sum_{j=1}^{N}\frac{2}{m}\mathbb{E}_{\mathcal{W}\times P}^{x,0}\left[\int_{(t_{j-1},t_{j}]}
\left|\int_{\mathbb{R}^2}\int_{0}^{t_{j-1}} -ik
\frac{e^{-(t_{j-1}-s)\omega(k)}}{\omega(k)}
\beta(k)
\left(e^{-ik\cdot X_r^c-X_s^c}-e^{-ik\cdot X_{t_{j-1}}^c}\right)dkds
\right|^2dr\right]\nonumber\\
&\le\sum_{j=1}^{N}\frac{8\pi^2}{m_b}\mathbb{E}_{\mathcal{W}\times P}^{x,0}\left[\int_{(t_{j-1},t_{j}]}
\left|\int_{\mathbb{R}^2}\int_{0}^{t_{j-1}} -ik
\frac{e^{-(t_{j-1}-s)\omega(k)}}{\omega(k)}
\beta(k)
\left(e^{-ik\cdot X_r^c}-e^{-ik\cdot X_{t_{j-1}}^c}\right)dkds
\right|dr\right].\nonumber\\
\end{align}
In the third equality and the final inequality, we used \eqref{eq: |z|^2 mu} and \eqref{eq:eva h}, respectively.
By using the inequality $|e^{-ik\cdot z}-1|\le 2|z|^{\alpha}|k|^{\alpha}$ ($k,z\in\mathbb{R}^2$) and the Jensen inequality, we obtain
\begin{align}\label{eq : fourth}
&\mathbb{E}_{\mathcal{W}\times P}^{x,0}\left[\int_{(t_{j-1},t_{j}]}
\left|\int_{0}^{t_{j-1}}\int_{\mathbb{R}^2} -ik
\frac{e^{-(t_{j-1}-s)\omega(k)}}{\omega(k)}
\beta(k)
\left(e^{-ik\cdot X_r^c}-e^{-ik\cdot X_{t_{j-1}}^c}\right)dkds
\right|dr\right] \nonumber\\
&\le\int_{(t_{j-1},t_{j}]}\int_{\mathbb{R}^2}
|k|^{1+{\alpha}}
\frac{1}{\omega(k)^2}
\beta(k)\left(\mathbb{E}_{\mathcal{W}\times P}\left[\left|X_r^c-X_{t_{j-1}}^c\right|\right]\right)^{\alpha}
dkdr\nonumber\\
&\le \frac{1}{1+\alpha/2}\left(\frac{t}{N}\right)^{{1+\frac{\alpha}{2}}}\left(\frac{2}{m}\right)^{\frac{\alpha}{2}} \int_{\mathbb{R}^2}
|k|^{1+\alpha}
\frac{1}{\omega(k)^2}
\beta(k)
dk\nonumber \\
&\le \frac{4\pi}{1+\alpha/2}\left(\frac{t}{N}\right)^{{1+\frac{\alpha}{2}}}\left(\frac{2}{m}\right)^{\frac{\alpha}{2}}
\left(\frac{1}{m_b^{2-\alpha}}+\frac{1}{1-\alpha}\right).
\end{align}
In the first inequality, we also used 
\begin{align*}
\mathbb{E}_{\mathcal{W}\times P}\left[\left|X_r^c-X_{t_{j-1}}^c\right|\right]
\le \left(\frac{2}{m}\right)^{\frac{1}{2}}(r-t_{j-1})^{\frac{1}{2}},
\end{align*}
which follows from the Schwarz inequality and \eqref{eq: |z|^2 mu}.
Thus it follows that
\begin{align}\label{3}
\mathbb{E}_{\mathcal{W}\times P}^{x,0}\left[\left|\sum_{j=1}^{N}\int_{(t_{j-1},t_{j}]\times\mathbb{R}^2}
z\cdot P_{3}^{c}(r)\,\widetilde{N}_c(drdz)\right|^2\right]
\le\frac{32{\pi}^3}{m_b(1+\alpha/2)}\frac{t^{1+\frac{\alpha}{2}}}{N^{\frac{\alpha}{2}}}\left(\frac{2}{m}\right)^{\frac{\alpha}{2}}
\left(\frac{1}{m_b^{2-\alpha}}+\frac{1}{1-\alpha}\right)
\end{align}
by \eqref{eq: third} and \eqref{eq : fourth}. Hence the lemma is proved by using \eqref{1,2} and \eqref{3}
\end{proof}
\begin{lemma}\label{lem I_4}
For each $N\in\mathbb{N}$, $\displaystyle{\sup_{x\in{\mathbb{R}^2}}}I_{4}^{c,N}(x)\to{0}$ as $c\to{\infty}$.
\begin{proof}
Fix $N\in{\mathbb{N}}$. By \eqref{eq:decomposition of X}, we have 
\begin{equation*}
\begin{aligned}
I_4^{c,N}(x)
&=\mathbb{E}_{\mathcal{W}\times P}^{x,0}\left[
\left|
\sum_{j=1}^{N}
h_{c}(t_{j-1})
\left(X_{t_j}^{c}-X_{t_{j-1}}^{c}\right)
-
\sum_{j=1}^{N}
h_{c}(t_{j-1})
\left(B_{\frac{t_j}{m}}-B_{\frac{t_{j-1}}{m}}\right)
\right|^2
\right]\\
&\le
\left(\frac{2{\pi}^2m}{m_b}\right)^2
\mathbb{E}_{\mathcal{W}\times P}\left[
\left|
\sum_{j=1}^{N}
\left|\left(X_{t_j}^{c}-X_{t_{j-1}}^{c}\right)
-\left(B_{\frac{t_j}{m}}-B_{\frac{t_{j-1}}{m}}\right)
\right|
\right|^2
\right] \to 0 
\end{aligned}
\end{equation*}
as $c\to{\infty}$. In the inequality, we used \eqref{eq:eva h}, and the convergence follows from
Lemma 3.1. Thus the proof of the lemma is complete.
\end{proof}
\end{lemma}
\begin{lemma} \label{lem I_5}
For each $N\in\mathbb{N}$, $\displaystyle{\sup_{x\in{\mathbb{R}^2}}}I_{5}^{c,N}(x)\to{0}$ as $c\to{\infty}$.    
\begin{proof}
By the Schwarz inequality, we have
\begin{align*}
I_{5}^{c,N}(x)
&\le N\sum_{j=1}^{N} \left(\mathbb{E}_{\mathcal{W}\times P}^{x,0}\left[ \left| h_{c}(t_{j-1}) - h(t_{j-1}) \right|^{4}  \right]\right)^{\frac{1}{2}}\left(\mathbb{E}_{\mathcal{W}}^{x}\left[\left|B_{\frac{t_j}{m}}-B_{\frac{t_{j-1}}{m}}\right|^4\right]\right)^{\frac{1}{2}} \\
&\leq N\left( \frac{4\pi^{2} m}{m_{b}}\right) ^{\frac{3}{2}} \sum_{j=1}^{N} \left(\mathbb{E}_{\mathcal{W}{\times}P}^{x,\,0}\left[ \left| h_{c}(t_{j-1}) - h(t_{j-1}) \right| \right]\right)^{\frac{1}{2}}\left(\mathbb{E}_{\mathcal{W}}^{0}\left[\left|B_{\frac{t_j}{m}}-B_{\frac{t_{j-1}}{m}}\right|^4\right]\right)^{\frac{1}{2}}.
\end{align*}
In the second equality, we used \eqref{eq:eva h}.  We have
\begin{align*}
&\sup_{x\in{\mathbb{R}^2}}\mathbb{E}_{\mathcal{W}{\times}P}^{x,\,0}\left[ \left| h_{c}(t_{j-1}) - h(t_{j-1}) \right| \right]\\   
&\le\int_{0}^{t_{j-1}} \int_{\mathbb{R}^{2}} \frac{1}{\omega(k)} e^{-(t_{j-1}-s)\omega(k)} |k| \mathbb{E}_{\mathcal{W}{\times}P}\left[ \left| e^{-ik\left(X_{t_{j-1}}^{\epsilon} - X_{s}^{\epsilon}\right)} - e^{-ik\left(B_{t_{j-1}/m} - B_{s}\right)} \right| \right] dkds.
\end{align*}
By Lemma 3.1, we have $\mathbb{E}_{\mathcal{W}\times P}\left[\left|
e^{-ik{\cdot}(X_r^c-X_s^c)}
-
e^{-ik(B_{\frac{r}{m}}-B_{\frac{s}{m}})}
\right|
\right]\to{0}$
as $c\to{\infty}$ for all $k\in{\mathbb{R}^2}$. Hence the right-hand side above converges to $0$ as $c\to{\infty}$ by \eqref{eq:eva h}
and the dominated convergence theorem. Thus we complete the lemma.
\end{proof}
\end{lemma}
\begin{lemma}\label{prop: conv martingale}
For $p\in \mathbb{N}$, it follows that
\begin{align}
\lim_{c{\to}\infty}\sup_{x\in\mathbb{R}^2}\mathbb{E}_{\mathcal{W}{\times}{P}}^{x,0}\bigl[|e^{M_t^{c,\infty}}-e^{M_{t}^{\infty}}|^p\bigr]=0.       
\end{align}
\begin{proof}
By the inequality $|e^a-e^b|\le e^{(a\vee b)}|a-b|$ $(a,b\in \mathbb{R})$, we see that
\begin{equation}
\begin{aligned}
\left(\mathbb{E}_{\mathcal{W}\times P}^{x,0}
\left[|e^{M_t^{c,\infty}}-e^{M_{t}^{\infty}}|^p\right]\right)^2
&\le
\left(\mathbb{E}_{\mathcal{W}\times P}^{x,0}
\left[e^{p (M_t^{c,\infty}\vee M_{t}^{\infty})}
|M_t^{c,\infty}-M_{t}^{\infty}|^p\right]\right)^2\\
&\le
\mathbb{E}_{\mathcal{W}\times P}^{x,0}
\left[e^{2p (M_t^{c,\infty}\vee M_{t}^{\infty})}
\right]
\mathbb{E}_{\mathcal{W}\times P}^{x,0}
\left[|M_t^{c,\infty}-M_{t}^{\infty}|^{2p}
\right]\\
&\le
\mathbb{E}_{\mathcal{W}\times P}^{x,0}\left[
e^{2p M_{t}^{\infty}}+
e^{2p M_t^{c,\infty}}
\right]
\mathbb{E}_{\mathcal{W}\times P}^{x,0}
\left[|M_t^{c,\infty}-M_{t}^{\infty}|^{2p}
\right]\\
&\le
D_{p,t}\mathbb{E}_{\mathcal{W}\times P}^{x,0}
\left[|M_t^{c,\infty}-M_{t}^{\infty}|^{2p}
\right].
\end{aligned}    
\end{equation}
Here, $D_{p,t}=\sqrt{2}\exp\Bigl(
\frac{8Kp^2t}{m_b}e^{\frac{16\pi p}{m_b}}\Big)+ e^{mt\left(\frac{4{\pi}^2p}{m_b}\right)^{2}}$ and the fourth inequality follows from \eqref{eq:b'dd M} and \eqref{eq: b'dd expM^c}.
Thus it suffices to show that 
\begin{align}\label{eq 2p-conv}
\lim_{c\to\infty}\sup_{x\in{\mathbb{R}^2}}\mathbb{E}_{\mathcal{W}\times P}^{x,0}\left[|M_t^{c,\infty}-M_{t}^{\infty}|^{2p}
\right]=0.   
\end{align}
By the Schwarz inequality, we have
\begin{equation}\label{eq: conv M_t^c^2p}
\begin{aligned}
\left(\mathbb{E}_{\mathcal{W}\times P}^{x,0}\left[|M_t^{c,\infty}-M_{t}^{\infty}|^{2p}
\right]\right)^2
&\le
\mathbb{E}_{\mathcal{W}\times P}^{x,0}\left[|M_t^{c,\infty}-M_{t}^{\infty}|^{4p-2}
\right]
\mathbb{E}_{\mathcal{W}\times P}^{x,0}\left[|M_t^{c,\infty}-M_{t}^{\infty}|^{2}
\right]\\
&\le 2^{4p-3}\mathbb{E}_{\mathcal{W}\times P}^{x,0}\left[|M_t^{c,\infty}|^{4p-2}+|M_{t}^{\infty}|^{4p-2}
\right]
\mathbb{E}_{\mathcal{W}\times P}^{x,0}\left[|M_t^{c,\infty}-M_{t}^{\infty}|^{2}
\right].
\end{aligned}    
\end{equation}
By using the Burkholder–Davis–Gundy inequality, it follows that
\begin{equation}\label{eq: BDG}
\begin{aligned}
\sup_{x\in\mathbb{R}^2}\mathbb{E}_{\mathcal{W}}^{x}\left[|M_{t}^{\infty}|^{4p-2}\right]
&\le\left((2p-1)(4p-3)\right)^{2p-1}t^{2p-2}
\mathbb{E}_{\mathcal{W}}\left[\int_{0}^{t}|h(r)|^{4p-2} dr\right]\\
&\le
\left(\frac{2{\pi}^2m}{m_b}\right)^{4p-2}\left((2p-1)(4p-3)\right)^{2p-1}t^{2p-1}.    
\end{aligned}
\end{equation}
In the second inequality, we used \eqref{eq:eva h}. Applying \eqref{eq:b'dd M^c} and \eqref{eq: BDG} 
to the right-hand side of \eqref{eq: conv M_t^c^2p}, we can see that 
\begin{equation}\label{eq: difference M and M_c}
\begin{aligned}
&\left(\mathbb{E}_{\mathcal{W}\times P}^{x,0}\left[|M_t^{c,\infty}-M_{t}^{\infty}|^{2p}
\right]\right)^2\\
&\le \left(\left(\frac{2{\pi}^2m}{m_b}\right)^{4p-2}\left((2p-1)(4p-3)\right)^{2p-1}t^{2p-1}
+c_{4p-2}\left(
\frac{t^{2p-1}}{m_b^{2p-1}}+\frac{t}{m_b^{4p-3}}\right)\right)
\mathbb{E}_{\mathcal{W}\times P}^{x,0}\left[|M_t^{c,\infty}-M_{t}^{\infty}|^{2}\right].
\end{aligned}    
\end{equation}
Thus we need to show 
$\displaystyle{\sup_{x\in{\mathbb{R}^2}}}\mathbb{E}_{\mathcal{W}\times P}\left[|M_t^{c,\infty}-M_{t}^{\infty}|^{2}\right]\to{0}$ as $c\to{\infty}$ uniformly in $x\in\mathbb{R}^2$ to complete the proof. Let $\varepsilon>0$ be arbitrarily. Then there exists some $N'\in\mathbb{N}$ such that 
$\displaystyle{\sup_{x\in\mathbb{R}^2,c>0}}I_3^{c,N}(x)\le\varepsilon/12$ and $\displaystyle{\sup_{x\in\mathbb{R}^2}}I_6^{N}(x)\le\varepsilon/12$ for $N>N'$ by Lemma 4.3 and the definition of $I_6^{N}(x)$. By Lemmas 4.1, 4.2, 4.4, 4.5, we have
\begin{align*}
\lim_{c\to\infty}\sup_{x\in\mathbb{R}^2}\mathbb{E}_{\mathcal{W}\times P}^{x,0}\left[|M_t^{c,\infty}-M_{t}^{\infty}|^{2}\right]
\le \varepsilon  
\end{align*}
for any $N>N'$. Taking the limit of both sides of \eqref{eq: difference M and M_c} as $c\to\infty$ under $N>N'$, we can obtain \eqref{eq 2p-conv}, which completes
the proof of the lemma.
\end{proof}
\end{lemma}
\subsection{Non-relativistic limit}
In the present section, we shall show the non-relativistic limit of $e^{-tH_N^{c,ren}}$. 
\begin{lemma}\label{eq: conv Lebesgue}
Let $p>1$ and $t>0$. Then it follows that
\begin{align}
\lim_{c\to\infty} \sup_{x\in\mathbb{R}^2}
\mathbb{E}_{\mathcal{W}\times P}^{x,0}
\left[
\left|e^{\pm L_t^{c,\infty}}-e^{\pm L_t^\infty}\right|^p
\right]=0.   
\end{align}
\begin{proof}
By the inequality $|e^a-e^b|\le e^{(a\vee b)}|a-b|$ $(a,b\in \mathbb{R})$ and \eqref{eq: uniform b'dd of L},  we see that
\begin{equation}
\begin{aligned}
\mathbb{E}_{\mathcal{W}\times P}^{x,0}
\left[
\left|e^{L_t^{c,\infty}}-e^{L_t^\infty}\right|^p
\right] 
&\le\mathbb{E}_{\mathcal{W}\times P}^{x,0}
\left[
e^{(p-1)(L_t^{c,\infty}{\vee}L_t^\infty)}2^{p-1}|L_t^{c,\infty}{\vee}L_t^\infty|^{p-1}\left|L_t^{c,\infty}-L_t^\infty\right|
\right] \\
&\le e^{\frac{2\pi (p-1)}{m_b}}\left(\frac{4\pi}{m_b}\right)^{p-1}
\mathbb{E}_{\mathcal{W}\times P}^{x,0}
\left[\left|L_t^{c,\infty}-L_t^\infty\right|
\right].
\end{aligned}  
\end{equation}
Furthermore, we have
\begin{equation}\label{eq: |L|}
\begin{aligned}
&\sup_{x\in{\mathbb{R}^2}}\mathbb{E}_{\mathcal{W}\times P}^{x,0}
\left[\left|L_t^{c,\infty}-L_t^\infty\right|
\right]\\
&\le\sup_{x\in{\mathbb{R}^2}}\mathbb{E}_{\mathcal{W}\times P}^{x,0}
\left[\int_{0}^{t}\int_{\mathbb{R}^2}\frac{e^{-(t-s)\omega(k)}}{\omega(k)}\beta_{c}(k)
\left|
e^{-ik{\cdot}(X_r^c-X_s^c)}
-
e^{-ik(B_{\frac{r}{m}}-B_{\frac{s}{m}})}
\right|dkds
\right]\\
&\qquad\qquad\qquad\qquad\qquad\qquad\qquad\qquad
+
\int_{0}^{t}\int_{\mathbb{R}^2}\frac{e^{-(t-s)\omega(k)}}{\omega(k)}
\left|\beta_{c}(k)
-\beta(k)\right|dkds.
\end{aligned}    
\end{equation}
We evaluate the first term of the right-hand side above. We have
\begin{equation}\label{eq: first of L}
\begin{aligned}
&\sup_{x\in{\mathbb{R}^2}}\mathbb{E}_{\mathcal{W}\times P}^{x,0}
\left[\int_{0}^{t}\int_{\mathbb{R}^2}\frac{e^{-(t-s)\omega(k)}}{\omega(k)}\beta_{c}(k)
\left|
e^{-ik{\cdot}(X_r^c-X_s^c)}
-
e^{-ik(B_{\frac{r}{m}}-B_{\frac{s}{m}})}
\right|dkds
\right]\\
&=
\int_{0}^{t}\int_{\mathbb{R}^2}\frac{e^{-(t-s)\omega(k)}}{\omega(k)^2}
\mathbb{E}_{\mathcal{W}\times P}\left[\left|
e^{-ik{\cdot}(X_r^c-X_s^c)}
-
e^{-ik(B_{\frac{r}{m}}-B_{\frac{s}{m}})}
\right|\right]dkds.
\end{aligned}
\end{equation}
We can see that $\mathbb{E}_{\mathcal{W}\times P}\left[\left|
e^{-ik{\cdot}(X_r^c-X_s^c)}
-
e^{-ik(B_{\frac{r}{m}}-B_{\frac{s}{m}})}
\right|\right]\to0$ as $c\to{\infty}$ for every $k\in\mathbb{R}^2$.
Thus the first term of the right-hand side in \eqref{eq: |L|} converges to $0$ as $c\to\infty$ by the dominated convergence theorem. The convergence of second one follows similarly to that of the first one. Hence the proof of the lemma is completed.
\end{proof}
\end{lemma}
\begin{lemma}\label{lem conv FF*}
Let $t\ge0$ and $p>1$. Then we have
\begin{align}
\lim_{c\to{\infty}}\sup_{x\in{\mathbb{R}^2}}
\mathbb{E}_{\mathcal{W}\times P}^{x,0}\left[\|
F_{\frac{t}{2}}(U_t^{+,c})F_{\frac{t}{2}}(U_t^{-,c})^{*}-F_{\frac{t}{2}}(U_t^{+})F_{\frac{t}{2}}(U_t^{-})^{*}\|^p
\right]=0.
\end{align}
\begin{proof}
By using \eqref{eq:b'dd of FF*} and \eqref{eq:diference of FF*2}, we have
\begin{equation*}
\begin{aligned}
&\mathbb{E}_{\mathcal{W}\times P}^{x,0}\left[\|
F_{\frac{t}{2}}(U_t^{+,c})F_{\frac{t}{2}}(U_t^{-,c})^{*}-F_{\frac{t}{2}}(U_t^{+})F_{\frac{t}{2}}(U_t^{-})^{*}\|^p
\right]\\  
&\le
2\left(\frac{4\pi t}{m_b}\right)^{p-1} \sup_{x\in{\mathbb{R}^2}}\mathbb{E}_{\mathcal{W}\times P}^{x,0}\left[\|
F_{\frac{t}{2}}(U_t^{+,c})F_{\frac{t}{2}}(U_t^{-,c})^{*}-F_{\frac{t}{2}}(U_t^{+})F_{\frac{t}{2}}(U_t^{-})^{*}\|
\right]\\
&\le4\left(\frac{4\pi t}{m_b}\right)^{p-1} e^{2\left(\frac{1}{t}{\vee}1\right)\left(\frac{6\pi t}{m_b}+1\right)}
\sup_{x\in{\mathbb{R}^2}}\mathbb{E}_{\mathcal{W}\times P}^{x,0}\left[\|U_t^{+,c}-U_t^{+}\|_{\omega}+\|U_t^{-,c}-U_t^{-}\|_{\omega}
\right].
\end{aligned}
\end{equation*} 
Hence it suffices to show that 
\begin{align*}
\lim_{c\to\infty}\sup_{x\in{\mathbb{R}^2}}\mathbb{E}_{\mathcal{W}\times P}^{x,0}
\left[\|U_t^{\pm,c}-U_t^{\pm}\|_{\omega}\right]=0.   
\end{align*}
By the Schwarz inequality, we have
\begin{align*}
&\left(\sup_{x\in{\mathbb{R}^2}}\mathbb{E}_{\mathcal{W}\times P}^{x,0}
\left[\|U_t^{\pm,c}-U_t^{\pm}\|_{\omega}\right]\right)^2\\
&\le\sup_{x\in{\mathbb{R}^2}}\mathbb{E}_{\mathcal{W}\times P}^{x,0}
\left[\|U_t^{\pm,c}-U_t^{\pm}\|_{L^2}^2\right]
+\sup_{x\in{\mathbb{R}^2}}\mathbb{E}_{\mathcal{W}\times P}^{x,0}
\left[
\left\|
\frac {U_t^{\pm,c}}{\sqrt{\omega}}-\frac{U_t^{\pm}}{\sqrt{\omega}}
\right\|_{L^2}^2
\right].
\end{align*}
Let $a\in[0,1]$. We shall show 
\begin{align}\label{conv test}
\lim_{c\to\infty}
\sup_{x\in{\mathbb{R}^2}}\mathbb{E}_{\mathcal{W}\times P}^{x,0}
\left[
\left\|
\frac {U_t^{\pm,c}}{{\omega}^{\frac{a}{2}}}-\frac{U_t^{\pm}}{{\omega}^{\frac{a}{2}}}
\right\|_{L^2}^2
\right]
=0.
\end{align}
We have
\begin{align*}
\mathbb{E}_{\mathcal{W}\times P}^{x,0}
\left[
\left\|
\frac {U_t^{\pm,c}}{{\omega}^{\frac{a}{2}}}-\frac{U_t^{\pm}}{{\omega}^{\frac{a}{2}}}
\right\|_{L^2}^2
\right]
=
\mathbb{E}_{\mathcal{W}\times P}^{x,0}
\left[
\left\|
\frac {U_t^{\pm,c}}{{\omega}^{\frac{a}{2}}}
\right\|_{L^2}^2
\right]+
\mathbb{E}_{\mathcal{W}\times P}^{x,0}
\left[
\left\|
\frac {U_t^{\pm}}{{\omega}^{\frac{a}{2}}}
\right\|_{L^2}^2
\right]
-
2\mathbb{E}_{\mathcal{W}\times P}^{x,0}
\left[
\left(
\frac {U_t^{{\pm},c}}{{\omega}^{\frac{a}{2}}},\frac {U_t^{\pm}}{{\omega}^{\frac{a}{2}}}
\right)
\right].
\end{align*}
The third term on the right-hand side follows from the Fourier transform of a function that is symmetric in $k$. From now on, we treat only the case of $-$, that of $+$ can be proved in the same way. We can see that
\begin{equation*}
\begin{aligned}
&
\left|
\mathbb{E}_{\mathcal{W}\times P}^{x,0}
\left[
\left\|
\frac {U_t^{-,c}}{{\omega}^{\frac{a}{2}}}
\right\|_{L^2}^2
\right]
-
\mathbb{E}_{\mathcal{W}\times P}^{x,0}
\left[
\left\|
\frac {U_t^{-}}{{\omega}^{\frac{a}{2}}}
\right\|_{L^2}^2
\right]
\right|\\
&\le
\int_{\mathbb{R}^2}\int_{0}^{t}\int_{0}^{t}
e^{-(t-s){\omega(k)}}e^{-(t-r){\omega(k)}}
\frac{1}{\omega(k)^{1+a}}
\mathbb{E}_{\mathcal{W}\times P}\left[\left|
e^{-ik{\cdot}(X_r^c-X_s^c)}
-
e^{-ik(B_{\frac{r}{m}}-B_{\frac{s}{m}})}
\right|
\right]dsdrdk.
\end{aligned}    
\end{equation*}
Since $\mathbb{E}_{\mathcal{W}\times P}\left[\left|
e^{-ik{\cdot}(X_r^c-X_s^c)}
-
e^{-ik(B_{\frac{r}{m}}-B_{\frac{s}{m}})}
\right|
\right]\to{0}$
as $c\to{\infty}$ for all $k\in{\mathbb{R}^2}$, we can obtain that
\begin{align}\label{conv double}
\lim_{c\to{\infty}}\sup_{x\in\mathbb{R}^2}
\left|
\mathbb{E}_{\mathcal{W}\times P}^{x,0}
\left[
\left\|
\frac {U_t^{-,c}}{{\omega}^{\frac{a}{2}}}
\right\|_{L^2}^2
\right]
-
\mathbb{E}_{\mathcal{W}\times P}^{x,0}
\left[
\left\|
\frac {U_t^{-}}{{\omega}^{\frac{a}{2}}}
\right\|_{L^2}^2
\right]
\right|=0.    
\end{align}
by the dominated convergence theorem. By the similarly way, we can also see that
\begin{align}\label{conv cross}
\lim_{c\to{\infty}}\sup_{x\in\mathbb{R}^2}
\left|
\mathbb{E}_{\mathcal{W}\times P}^{x,0}
\left[
\left(
\frac {U_t^{{-},c}}{{\omega}^{\frac{a}{2}}},\frac {U_t^{-}}{{\omega}^{\frac{a}{2}}}
\right)
\right]
-
\mathbb{E}_{\mathcal{W}\times P}^{x,0}
\left[
\left\|
\frac {U_t^{-}}{{\omega}^{\frac{a}{2}}}
\right\|_{L^2}^2
\right]
\right|=0.        
\end{align}
By \eqref{conv double} and \eqref{conv cross}, we can obtain \eqref{conv test}.
Substituting $a=0,1$ into this, we complete the proof of the lemma.
\end{proof}
\end{lemma}
We are now in a position to state the main theorem of this paper.
\begin{theorem}\label{eq: non-rel}
For $t\ge0$, we have
\begin{align}
\operatorname*{s-lim}_{c\to{\infty}}e^{-t{H_N^{c,ren}}}=e^{-tH_{N}^{ren}}.    
\end{align}
\begin{proof}
Since $C_{0}^{\infty}(\mathbb{R}^2)\hat{\otimes}\mathcal{F}_{b}$ is dense in $\mathcal{F}_{N}$ and $\|e^{-t{H_N^{c,ren}}}\|$ is uniformly bounded in $c>0$ by Corollary~\ref{cor: b'dd of ren-rel Hamiltonian}, it suffices to show that
\begin{align*}
\lim_{c\to{\infty}}(f\otimes\Psi,e^{-t{H_N^{c,ren}}}g\otimes\Phi)=(f\otimes\Psi,e^{-tH_{N}^{ren}}g\otimes\Phi)   
\end{align*}
for $f,g\in C_{0}^{\infty}(\mathbb{R}^2)$, $\Psi,\Phi \in \mathcal{F}_{b}$ by the limiting argument.
By Theorem~\ref{thm:FKF of Ren} and Proposition~\ref{prop: FKF H_c^re}, we can see that
\begin{align}
\left|(f\otimes\Psi,e^{-t{H_N^{c,ren}}}g\otimes\Phi)-(f\otimes\Psi,e^{-tH_{N}^{ren}}g\otimes\Phi)\right|
\le \sum_{i=1}^{4}J_i^{c},
\end{align}
where
\begin{align*}
&J_1^{c}=\int_{\mathbb{R}^2}|f(x)|\mathbb{E}_{\mathcal{W}\times{P}}^{x,0}\left[e^{-\int_0^{t}
V(X_{s}^{c}){ds}}e^{S_t^{c,ren}}\left|g(X_t^c)-g(B_{\frac{t}{m}})\right|\left|\left({\Psi},F_{\frac{t}{2}}(U_t^{+,c})F_{\frac{t}{2}}(U_t^{-,c})^{*}\Phi\right)_{\mathcal{F}_b}\right|\right]dx,\\
&J_2^{c}=\int_{\mathbb{R}^2}\left|f(x)\right|\mathbb{E}_{\mathcal{W}\times{P}}^{x,0}\left[e^{S_t^{c,ren}}|g(B_{\frac{t}{m}})|\left|e^{-\int_0^{t}
V(X_{s}^{c}){ds}}-e^{-\int_0^{t}
V(B_{\frac{s}{m}}){ds}}\right|\left|\left({\Psi},F_{\frac{t}{2}}(U_t^{+,c})F_{\frac{t}{2}}(U_t^{-,c})^{*}\Phi\right)_{\mathcal{F}_b}\right|\right]dx,\\ 
&J_3^{c}=\int_{\mathbb{R}^2}|f(x)|\mathbb{E}_{\mathcal{W}\times{P}}^{x,0}\left[e^{-\int_0^{t}
V(B_{\frac{s}{m}}){ds}}|g(B_{\frac{t}{m}})||e^{S_t^{c,ren}}-e^{S_t^{ren}}|\left|\left({\Psi},F_{\frac{t}{2}}(U_t^{+,c})F_{\frac{t}{2}}(U_t^{-,c})^{*}\Phi\right)_{\mathcal{F}_b}\right|\right]dx,\\
&J_4^{c}=\int_{\mathbb{R}^2}|f(x)|\mathbb{E}_{\mathcal{W}\times{P}}^{x,0}\left[e^{-\int_0^{t}
V(B_{\frac{s}{m}}){ds}}e^{S_t^{ren}}|g(B_{\frac{t}{m}})|\left|\left({\Psi},(F_{\frac{t}{2}}(U_t^{+,c})F_{\frac{t}{2}}(U_t^{-,c})^{*}-F_{\frac{t}{2}}(U_t^{+})F_{\frac{t}{2}}(U_t^{-})^{*})\Phi\right)_{\mathcal{F}_b}\right|\right]dx.     
\end{align*}
First, we show $J_1^{c}\to{0}$ as $c\to{\infty}$. By the Schwarz inequality and the bound \eqref{eq b'dd FF* c}, we have
\begin{equation}
\begin{aligned}\label{conv J_1}
|J_1^{c}|^2
&\le
K_{t,V}^{1}\|f\|_{L^2}^2\|\Psi\|_{\mathcal{F}_b}^2
\|\Phi\|_{\mathcal{F}_b}^2\int_{\mathbb{R}^2}\mathbb{E}_{\mathcal{W}\times{P}}^{x,0}\Bigl[e^{2S_t^{c,ren}}\Bigr]\mathbb{E}_{\mathcal{W}\times{P}}^{x,0}\Bigl[|g(X_t^c)-g(B_\frac{t}{m})|^2\Bigr]dx\\
&\le 
\sqrt{2}\exp\Bigl(
\frac{8Kp^2t}{m_b}e^{\frac{4\pi p}{m_b}}+\frac{4\pi p }{m_b}\Bigr)K_{t,V}^{1}
\int_{\mathbb{R}^2}\mathbb{E}_{\mathcal{W}\times{P}}^{x,0}\Bigl[|g(X_t^c)-g(B_\frac{t}{m})|^2\Bigr]dx,
\end{aligned}  
\end{equation} 
where $K_{t,V}^{1}=\exp\Bigl(2t\|V\|_{\infty}+\left(\frac{32}{t} \wedge 16 \right) \frac{2(1 + t^2) \pi}{m_b^2}\Bigr)$.
We used the bound \eqref{eq: b'dd expS^c} in the second inequality. By It\^o formula, we have
\begin{equation}\label{use Ito}
\begin{aligned}
\int_{\mathbb{R}^2}\mathbb{E}_{\mathcal{W}\times{P}}^{x,0}\Bigl[|g(X_t^c)-g(B_{\frac{t}{m}})|^2\Bigr]dx
\le2\int_{\mathbb{R}^2}\mathbb{E}_{\mathcal{W}\times{P}}^{x,0}\left[\left|
\int_{\frac{t}{m}}^{T_{t}^{c}}{\nabla}g(B_s){\cdot}dB_s\right|^2+\left|
\frac{1}{2}\int_{\frac{t}{m}}^{T_{t}^{c}}{\Delta}g(B_s)ds\right|^2\right]dx.
\end{aligned}
\end{equation}
We show the right-hand side of \eqref{use Ito} converges to $0$ as $c\to{\infty}$. Because of the same argument, we only show the first one.  By the It\^o isometry, we have
\begin{equation*}
\begin{aligned}
\int_{\mathbb{R}^2}\mathbb{E}_{\mathcal{W}\times{P}}^{x,0}\left[\left|
\int_{\frac{t}{m}}^{T_{t}^{c}}{\nabla}g(B_s){\cdot}dB_s\right|^2\right]dx
\le \|{\nabla}g\|_{L^2}^2\mathbb{E}_{{P}}^{0}\left[\left|T_t^c-\frac{t}{m}\right|\right]\to0
\end{aligned}    
\end{equation*}
as $c\to\infty$. Thus the left hand side of \eqref{use Ito} converges to $0$ as $c\to{\infty}$, which implies $J_{1}^c\to0$ as $c\to{\infty}$.
Next, we show $J_2^{c}\to{0}$ as $c\to{\infty}$. By the same calculation as \eqref{conv J_1}, we can see that
\begin{equation}\label{conv J_2}
\begin{aligned}
|J_2^{c}|^2 
&\le
K_{t,V}^{2}
\int_{\mathbb{R}^2}
\mathbb{E}_{\mathcal{W}\times{P}}^{x,0}\left[\left|\int_{0}^{t}V(X_s^c)-V(B_{\frac{s}{m}})ds\right|^2|g(B_\frac{t}{m})|^2\right]dx.\\
\end{aligned}    
\end{equation}
Here, $K_{t,V}^{2}=\sqrt{2}\exp\Bigl(
\frac{8Kp^2t}{m_b}e^{\frac{4\pi p}{m_b}}+\frac{4\pi p }{m_b}\Bigr)K_{t,V}^{1}$. Since $V\in{C_{b}^{1}(\mathbb{R}^2)}$, we have
\begin{equation*}
\begin{aligned}
\mathbb{E}_{\mathcal{W}\times{P}}^{x,0}\left[\left|\int_{0}^{t}V(X_s^c)-V(B_{\frac{s}{m}})ds\right|^2|g(B_\frac{t}{m})|^2\right]
\le 4\|g\|_{\infty}^2\|{\nabla}{V}\|_{\infty}^2\mathbb{E}_{\mathcal{W}\times{P}}^{x,0}\int_{0}^{t}\Bigl[|X_s^c-B_{\frac{s}{m}}|^2\Bigr]ds 
\to 0
\end{aligned}    
\end{equation*}
as $c\to{\infty}$ for every $x\in{\mathbb{R}^2}$ by Lemma~\ref{lem conv X_t}. Thus, the right-hand side of \eqref{conv J_2} converges to $0$ as $c\to{\infty}$ by the dominated convergence theorem. 
Next, we show $J_3^c\to0$ as $c\to\infty$. We have
\begin{equation*}
\begin{aligned}
|J_3^c|^2&\le
K_{t,V}^{1}\|f\|_{L^2}^2\|\Psi\|_{\mathcal{F}_b}^2
\|\Phi\|_{\mathcal{F}_b}^2\sup_{x\in{\mathbb{R}^2}}\left[\left|e^{S_t^{c,ren}}-e^{S_t^{ren}}\right|^2\right]\int_{\mathbb{R}^2}\mathbb{E}_{\mathcal{W}}^{x}[|g(B_\frac{t}{m})|^2]dx\\
&=
K_{t,V}^{1}\|f\|_{L^2}^2\|g\|_{L^2}^2\|\Psi\|_{\mathcal{F}_b}^2
\|\Phi\|_{\mathcal{F}_b}^2\sup_{x\in{\mathbb{R}^2}}\left[\left|e^{S_t^{c,ren}}-e^{S_t^{ren}}\right|^2\right].
\end{aligned}
\end{equation*}
By the Schwarz inequality, we can see that
\begin{align}\label{eq: conv S_t^c}
&\sup_{x\in\mathbb{R}^2}
\mathbb{E}_{\mathcal{W}\times P}^{x,0}
\left[
\left|e^{S_t^{c,ren}}-e^{S_t^{ren}}\right|^2
\right]
\notag\\
&\leq
2\Bigg(
\sup_{x\in\mathbb{R}^2}
\mathbb{E}_{\mathcal{W}\times P}^{x,0}
\left[
e^{-2L_t^{c,\infty}}
\left|e^{M_t^{c,\infty}}-e^{M_t^\infty}\right|^2
\right]+
\sup_{x\in\mathbb{R}^2}
\mathbb{E}_{\mathcal{W}\times P}^{x,0}
\left[
e^{2M_t^{c,\infty}}
\left|e^{-L_t^{c,\infty}}-e^{-L_t^\infty}\right|^2
\right]
\Bigg)
\notag\\
&\leq
2\Biggl\{
\sup_{x\in\mathbb{R}^2}
\left(
\mathbb{E}_{\mathcal{W}\times P}^{x,0}
\left[
e^{-4L_t^{c,\infty}}
\right]
\right)^{1/2}
\sup_{x\in\mathbb{R}^2}
\left(
\mathbb{E}_{\mathcal{W}\times P}^{x,0}
\left[
\left|e^{M_t^{c,\infty}}-e^{M_t^\infty}\right|^4
\right]
\right)^{1/2}
\notag\\
&\hspace{3.5cm}
+
\sup_{x\in\mathbb{R}^2}
\left(
\mathbb{E}_{\mathcal{W}\times P}^{x,0}
\left[
e^{4M_t^{c,\infty}}
\right]
\right)^{1/2}
\sup_{x\in\mathbb{R}^2}
\left(
\mathbb{E}_{\mathcal{W}\times P}^{x,0}
\left[
\left|e^{-L_t^{c,\infty}}-e^{-L_t^\infty}\right|^4
\right]
\right)^{1/2}
\Biggr\}\\
&\leq
2\Biggl\{
e^{\frac{4\pi }{m_b}}
\sup_{x\in\mathbb{R}^2}
\left(
\mathbb{E}_{\mathcal{W}\times P}^{x,0}
\left[
\left|e^{M_t^{c,\infty}}-e^{M_t^\infty}\right|^4
\right]
\right)^{1/2}
\notag\\
&\hspace{3.5cm}
+
\sqrt{2}\exp\left(\frac{16Kt}{m_b^2}e^{\frac{32 p \pi}{m_b}}\right)
\sup_{x\in\mathbb{R}^2}
\left(
\mathbb{E}_{\mathcal{W}\times P}^{x,0}
\left[
\left|e^{-L_t^{c,\infty}}-e^{-L_t^\infty}\right|^4
\right]
\right)^{1/2}
\Biggr\}.\notag
\end{align}
In the final inequality, we used \eqref{eq:b'dd L^c} and \eqref{eq: b'dd expM^c}. The two terms of the most right-hand side in \eqref{eq: conv S_t^c} converge to $0$ as $c\to{\infty}$ by Lemmas~\ref{prop: conv martingale} and \ref{eq: conv Lebesgue}. Thus it follows that $J_3^{c}\to0$ as $c\to\infty$. By the similar argument to above and Lemma~\ref{lem conv FF*}, we can show that $J_4^c\to{0}$ as $c\to\infty$. Thus the proof of the theorem is completed.  
\end{proof}
\end{theorem}

\section*{Acknowledgments}
The author would like to express his deepest gratitude to Professor Fumio Hiroshima for his invaluable comments on the structure of this paper and for meticulously pointing out several mathematical errors in an earlier draft. His suggestions were instrumental in improving both the logical clarity and the mathematical rigor of this work. The author also gratefully acknowledges the support provided by the Joint Graduate School of Mathematics for Innovation (JGMI), Kyushu University. The author used ChatGPT (OpenAI) and Claude (Anthropic) for assistance in discussing mathematical ideas and improving the organization and clarity of the manuscript. All mathematical arguments and results were carefully reviewed and verified by the author.

\end{document}